\documentclass[copyright,creativecommons]{eptcs}
\usepackage[T1]{fontenc}

\usepackage{iftex}

\ifpdf
\usepackage{underscore}         
\usepackage[T1]{fontenc}        
\else
\usepackage{breakurl}           
\fi

\usepackage{amssymb,amsmath,amsthm}
\usepackage[capitalize]{cleveref}
\usepackage{xspace}
\usepackage{graphicx}
\usepackage[table,xcdraw,dvipsnames]{xcolor}
\usepackage{tikz}
\usetikzlibrary{arrows,automata,decorations.pathmorphing,positioning,shapes,shapes.geometric,fit,calc}
\usepackage{multicol}

\theoremstyle{plain}
\newtheorem{theorem}{Theorem}
\newtheorem{lemma}{Lemma}
\newtheorem{proposition}{Proposition}

\newcommand{\Subject}[1]{\paragraph*{#1}}
\newcommand{\St}{~|~}
\newcommand{\SmallSpace}{\vspace{0.1cm}}

\newcommand{\ProofPart}[1]{\vspace{0.1cm}\noindent\textit{#1.}\par{}}

\newcommand{\con}{\cdot}

\newcommand{\tuple}[1]{\langle #1  \rangle}
\newcommand{\pair}{\tuple}
\renewcommand{\phi}{\varphi}
\renewcommand{\epsilon}{\varepsilon}

\newcommand{\Nat}{\ensuremath{\mathbb{N}}\xspace}
\newcommand{\Int}{\ensuremath{\mathbb{Z}}\xspace}
\newcommand{\Rat}{\ensuremath{\mathbb{Q}}\xspace}

\newcommand{\CompClass}[1]{{\textsc{#1}}\xspace}

\newcommand{\PSpace}{\CompClass{PSpace}}

\newcommand{\A}{{\cal A}}
\newcommand{\B}{{\cal B}}
\newcommand{\C}{{\cal C}}
\newcommand{\D}{{\cal D}}

\renewcommand{\H}{{\cal H}}
\newcommand{\J}{{\cal J}}
\newcommand{\K}{{\cal K}}
\renewcommand{\P}{{\cal P}}

\newcommand{\trans}[3]{#1\xrightarrow[]{#2}#3}

\newcommand{\emptyword}{\varepsilon}

\newcommand{\start}{start}
\newcommand{\NegSink}{(\emptyset)}

\newcommand{\Func}[1]{{\mathsf{#1}}}
\newcommand{\Gap}{\Func{gap}}
\newcommand{\Cost}{\Func{cost}}

\newcommand{\Status}[1]{{\textsf{#1}}\xspace}
\newcommand{\HasZero}{\Status{Has0}}
\newcommand{\CanLeadToZero}{\Status{CanLeadTo0}}
\newcommand{\CannotLeadToZero}{\Status{CannotLeadTo0}}

\newcommand{\LeqNEP}{$\leq$\textsf{-NonEmptiness}}
\newcommand{\LeqNEF}{\LeqNEP$_F$\xspace}
\newcommand{\LeqNEI}{\LeqNEP$_I$\xspace}
\newcommand{\LeqNEFI}{\LeqNEP$_{F/I}$\xspace}

\newcommand{\LNEP}{$<$\textsf{-NonEmptiness}}
\newcommand{\LNEF}{\LNEP$_F$\xspace}
\newcommand{\LNEI}{\LNEP$_I$\xspace}
\newcommand{\LNEFI}{\LNEP$_{F/I}$\xspace}

\newcommand{\ExactP}{\textsf{ExactValue}}
\newcommand{\ExactF}{\ExactP$_F$\xspace}
\newcommand{\ExactI}{\ExactP$_I$\xspace}
\newcommand{\ExactFI}{\ExactP$_{F/I}$\xspace}

\newcommand{\GeqNUP}{$\geq$\textsf{-NonUniversality}}
\newcommand{\GeqNUF}{\GeqNUP$_F$\xspace}
\newcommand{\GeqNUI}{\GeqNUP$_I$\xspace}
\newcommand{\GeqNUFI}{\GeqNUP$_{F/I}$\xspace}

\newcommand{\GNUP}{$>$\textsf{-NonUniversality}}
\newcommand{\GNUF}{\GNUP$_F$\xspace}
\newcommand{\GNUI}{\GNUP$_I$\xspace}
\newcommand{\GNUFI}{\GNUP$_{F/I}$\xspace}

\newcommand{\AtLeastAsHard}{\gtrsim}
\newcommand{\EquallyHard}{\sim}

\title{Discounted-Sum Automata -- Reductions between the Universality Problems}

\author{Udi Boker\thanks{Research supported by the Israel Science Foundation grant 2410/22.}
	\institute{Reichman University, Herzliya, Israel}
	\email{udiboker@runi.ac.il}}
\def\titlerunning{Discounted-Sum Automata -- Reductions between the Universality Problems}
\def\authorrunning{Udi Boker}
\begin{document}
	\maketitle
	
	\begin{abstract}
		A nondeterministic discounted-sum automaton (NDA) values runs by the discounted sum of their transition weights: in a $\lambda$-NDA, the weight in position $i$ is divided by $\lambda^i$, for a rational discount factor $\lambda>1$. The value of a finite or infinite word is the infimum over the values of all runs on that word. This formalism captures systems in which present events have greater impact than future ones, a standard paradigm in economics and other disciplines.
		
		The universality problem of an NDA is often considered via its negation, the nonuniversality problem, which asks whether there exists some word with value above $0$ (or, in its non-strict variant, at least $0$); and the exact-value problem asks whether some word has value exactly $0$. 
		Considering both finite and infinite words, together with strict and non-strict comparisons, yields six natural decision problems.
		None of them is currently known to be decidable or undecidable, and their mutual relationships have remained unclear.
		
		We study the computational relationships among these six problems, and show that the exact-value problem on infinite words is at least as hard as the $\geq$-nonuniversality problem on infinite words, while the four other problems are interreducible: exact-value, $\geq$-nonuniversality, and $>$-nonuniversality on finite words, and $>$-nonuniversality on infinite words.
	\end{abstract}
	
	\section{Introduction} \label{sec:intro}
	Discounted summation is a standard paradigm in economics and various other disciplines, and consequently plays a prominent role in computational models such as Markov decision processes (e.g.,~\cite{DiscountedMarkov,DiscountedDeterministicMarkov,CFW13}), reinforcement learning (e.g.,~\cite{IntroductionToReinforcementLearning,ABBJ22}), games (e.g.,~\cite{ZP96,Andersson06,DiscountingInSystems,HPR16}), and automata (e.g.,~\cite{Skew,AlternatingWeightedAutomata,ExpressivenessQuantitativeLanguages,CDH10,RBV23}). 
	It formalizes the intuition that immediate rewards outweigh delayed rewards, while distant costs matter less than immediate ones.
	
	A nondeterministic discounted-sum automaton (NDA, formally defined in  \cref{sec:Preliminaries}) has transition weights and a fixed discount factor $\lambda > 1$. 
	The value of a (finite or infinite) run is the discounted summation of the weights along the transitions, where the weight in the $i$th position of the run is divided by $\lambda^i$. 
	The value of a (finite or infinite) word is the infimum of the values of the automaton runs on it.
	
	The nonemptiness, nonuniversality, and exact-value problems of an NDA $\A$ are central in the usage of NDAs for quantitative verification \cite{CDH10,CFW13,CDH17,FLW20,BRU21,Sug23,CHMS25}, and can be framed together as questions on the existence of a nonempty finite (subscript $F$) or infinite (subscript $I$) word $w$ on which $\A$ has a value below $0$, equal to $0$, or above $0$:
	\begin{multicols*}{2}
		\begin{itemize}
			\item \LNEFI:~~ $\A(w)<0$?
			\item \GNUFI: $\A(w)>0$?
			\item \ExactFI:\hspace{1.15cm} $\A(w)=0$?
			\item \LeqNEFI:~~ $\A(w)\leq 0$?
			\item \GeqNUFI: $\A(w)\geq 0$?
		\end{itemize}
	\end{multicols*}
	
	In addition to the [in]equality type ($<, \leq, =, \geq, >$) and word type (finite, infinite), one also considers the automaton type -- whether it is deterministic or nondeterministic.
	
	Since NDAs interpret nondeterminism as infimum, the nonemptiness problems are easy:
	\begin{itemize}
		\item \LNEI and \LeqNEI: There is a polynomial solution,
		by reduction to one-player discounted-payoff games. See \cite[Theorem 3]{CDH10} for the nonemptiness solution and \cite{Andersson06} for the algorithm of solving discounted-payoff games.
		\item \LNEF: At first glance, the problem cannot be reduced to discounted-payoff games, as the latter consider infinite plays. Yet, there is a polynomial solution by reduction to the \LNEI problem \cite[Theorem 5.5]{BH25}. 
		\item \LeqNEF: There is no explicit solution for it in the literature, yet a \PSpace solution can be derived from the results in \cite{TDS}, as shown in \cref{cl:LeqNEF}.
	\end{itemize}

	Considering deterministic discounted-sum automata (DDAs), the nonuniversality problems are also easy, as they can be reduced to the nonemptiness problems, by multiplying all transition weights by $(-1)$. 
	As for the exact-value problem of DDAs, it is in \PSpace with respect to finite words \cite[Theorem 26]{TDS}, while its decidability with respect to infinite words is a notoriously difficult open problem, already for a single-state automaton, in which setting it is called the target discounted-sum (TDS) problem \cite{TDS,CDH17}. 
	
	Considering nondeterministic automata, the decidability of the exact-value and nonuniversality problems is open since NDAs were introduced in 2008 \cite{CDH08}, for both finite and infinite words.
	It is only known to be decidable when restricting the discount factor to be an integer \cite{BH14,ComparatorAutomataInQuantitativeVerification,RBV23,AD24}.
	These six open problems are related to various open problems in computer science, concerning dynamical systems \cite{BKP18,GKO23}, Markov decision processes \cite{CNPRZ17,CFW13}, games \cite{BRV23,BMV23}, reinforcement learning \cite{ABBJ22}, and more.
	In particular, if the $\geq$-nonuniversality problem on infinite words is decidable, then so is the TDS problem and the membership problem in the middle-$k$th Cantor set \cite[Theorems 29, 34]{TDS}.
	
	The connections between the different variants of the exact-value and nonuniversality problems are also unclear, which is the focus of this work.
	
\begin{figure}[h]
		\resizebox{\textwidth}{!}{
			\begin{tikzpicture}[semithick,initial text=, every initial by arrow/.style={|->},state/.style={circle, draw, thick, minimum size=0.9cm,inner sep=0,outer sep=0}]
				
				\node[anchor=west]  (ExactF) at (-0.5,0) { \ExactF};
				\node (R1) [below of = ExactF, xshift = -0.8cm, yshift = 0.2cm, rotate = 270] {\color{blue}\Large $\mathbf{\AtLeastAsHard}$} ;
				\node (T1) [right of = R1, xshift = -0.35cm, yshift = -0.2cm] {\footnotesize Thm.\!\! \ref{cl:GEQNUtoEV}};
				\node (R1') [below of = ExactF, xshift = 0.8cm, yshift = 0.2cm, rotate = 90] {\color{blue}\Large $\mathbf{\AtLeastAsHard}$} ;
				\node (T1') [right of = R1', xshift = -0.3cm, yshift = -0.2cm] {\footnotesize Thm.\!\! \ref{cl:ExactToGeq}};
				
				\node(GeqNUF)  [below of = ExactF, xshift = 0cm, yshift = -0.6cm] { \GeqNUF};
				\node (R2) [right of = GeqNUF, anchor=west, xshift = 0.5cm, yshift = -0.1cm] {\color{blue}\LARGE $\EquallyHard$} ;
				\node (T2) [right of = R2, xshift = -0.45cm, yshift = -0.2cm] {\footnotesize Thm.\!\! \ref{cl:GEfEqualsGf}};
				
				\node  (GNUF) [right of = R2, anchor=west, xshift = -0.7cm, yshift = 0.1cm]  { \GNUF};
				\node (R3) [right of = GNUF,  anchor=west, xshift = 0.5cm, yshift = -0.1cm] {\color{blue}\LARGE $\EquallyHard$} ;
				\node (T3) [right of = R3, xshift = -0.45cm, yshift = -0.2cm] {\footnotesize Thm.\!\! \ref{cl:GNUFequalsGNUI}};
				\node (GNUI)  [right of = R3, anchor=west, xshift = -0.7cm, yshift = 0.1cm] {\GNUI};
				
				\node[anchor=west]  (ExactI) at (11,0) { \ExactI};
				\node (R4) [below of = ExactI, xshift = 0cm, yshift = 0.25cm, rotate = 270] {\color{blue}\Large $\AtLeastAsHard$} ;
				\node (T4) [right of = R4, xshift = -0.35cm, yshift = -0.2cm] {\footnotesize Thm.\!\! \ref{cl:GEQNUtoEV}};
				\node  (GeqNUI) [below of = ExactI, xshift = 0cm, yshift = -0.6cm] { \GeqNUI};
				
			\end{tikzpicture}
		}
		
		\caption{The reductions we show between the nonuniversality and exact-value problems of discounted-sum automata on finite (subscript F) and infinite (subscript I) words. $P {\color{blue}\AtLeastAsHard} P'$ marks that $P'$ is reducible to $P$, namely if $P$ is decidable then so is $P'$, and $P {\color{blue}\EquallyHard} P'$ marks interreducibility.}
		\label{fig:RelativeHardness}
	\end{figure}
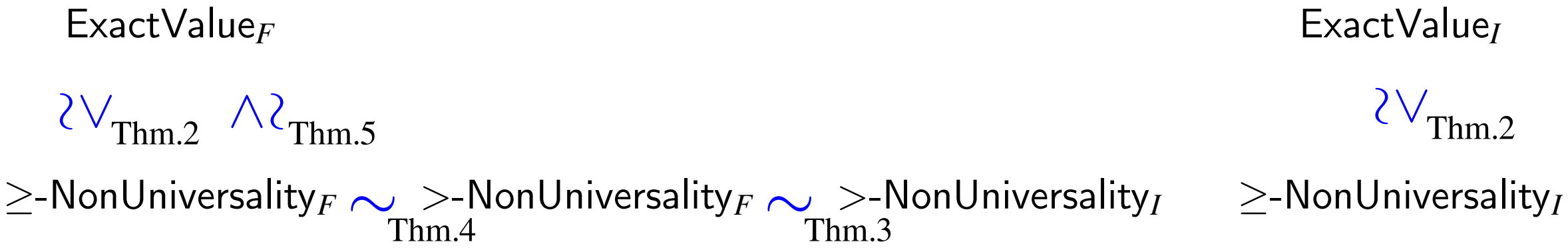

	\noindent{\bf We show} that the exact-value problem is at least as hard as the $\geq$-nonuniversality problem on infinite words, while the other four problems, namely exact-value,  $\geq$-nonuniversality and $>$-nonuniversality on finite words, and  $>$-nonuniversality on infinite words are interreducible, in the sense that if one of them is decidable then so are all the others.
	(See \cref{fig:RelativeHardness}.)
	
	\Subject{Key Ideas and Novelty in the Reductions}
	The reduction of the $\geq$-nonuniversality problem to the exact-value problem, with respect to both finite and infinite words, is obtained by a simple construction, as detailed in \cref{sec:GeqToExact} and illustrated in \cref{fig:AdditionalZeroLoop}.
	
	For the other reductions, we first characterize the problems by the \emph{gap-tree} of the considered NDA $\A$ (\cref{sec:Characterization}). 
	Intuitively, the gap of a run $r$ of $\A$ on a finite word $u$ stands for the weight that a continuation $r'$ of $r$ should save, such that the total value of $r\con r'$ will be $0$. For each state $q$, the gap with respect to $u$ is the minimum such gap among runs reaching $q$ (or $\infty$ if no such run exists). The gap-tree of $\A$ has a node for every finite word $u$, storing the tuple of gaps of $\A$'s states with respect to $u$.
	The provided characterization directly implies that all of the problems are in RE or co-RE, and is instrumental in the reductions. While it is customary to use gaps in works on NDAs,
	our usage of the gap-tree and its analysis are novel.
	
	A central insight to our reductions is that one can alter the gaps of selected states while preserving the gaps of others and, when needed, preserving the values of infinite runs.
	Transition weight-shifting is considered in previous works, however it results in changing run values. The novelty here is in our surgical manipulation of gaps.
	This insight together with the gap-tree characterization of the problems allows us to interreduce the $>$-nonuniversality problems with respect to finite and infinite words (\cref{sec:GOnFiniteAndInfiniteWords}).
	
	For the interreductions between the $\geq$-nonuniversality and $>$-nonuniversality problems on finite words (\cref{sec:GeqAndGOnFiniteWords}), and for the reduction from the exact-value problem to the $\geq$-nonuniversality problem on finite words (\cref{sec:ExactToGeqOnFiniteWords}), we further provide an insight on how partial information on 0-valued \emph{words}, the recognition of 0-valued finite \emph{runs}, can be leveraged to relate the universality problems. On top of it, we perform some more involved gap manipulations, combined with an interplay among deterministic automata, nondeterministic automata, and their products.
	
	\section{Preliminaries}\label{sec:Preliminaries}
	
	An \emph{alphabet} $\Sigma$ is an arbitrary finite set, and a \emph{word} over $\Sigma$ is a finite or infinite sequence of letters in $\Sigma$, with $\emptyword$ for the empty word. 
	We write $\Sigma^*$ and $\Sigma^\omega$ for the sets of all finite words and infinite words, respectively, over $\Sigma$, and $\Sigma^+$ for the set of all finite words except for the empty word, i.e., $\Sigma^+=\Sigma^*\setminus\{\emptyword\}$.
	We denote the concatenation of a finite word $u$ and a finite or infinite word $w$ by $u\con w$, or simply by $uw$.
	For a word $w=w[0] w[1] w[2] \ldots$, we denote the sequence of its letters starting at index $i$ and ending at index $j$ as $w[i..j]=w[i] w[i+1]\ldots w[j]$.
	
	A \emph{nondeterministic discounted-sum automaton} (NDA) with a rational discount factor\footnote{Discount factors are often defined as numbers between $0$ and $1$, under which setting, transition weights are multiplied by these factors rather than divided by them.
		Discount factors are usually assumed to be rational, while \cite{Bok24} studies their extension to real values. When the discount factor is an integer, all the considered problems are known to be decidable \cite{BH14}.} $\lambda>1$ (called $\lambda$-NDA) on finite or infinite words, is a tuple $\A = \tuple{\Sigma, Q, \iota, \delta, \gamma}$ over an alphabet $\Sigma$, with a finite set of states $Q$, an initial state $\iota\in Q$, a transition relation $\delta \subseteq Q \times \Sigma \times Q$, and a weight function $\gamma: \delta\to\Rat$. We often write $\trans{q}{\sigma:x}{q'}$ for the transition $t=(q,\sigma,q')$, where $\gamma(t)=x$.
	
	A \emph{run} of $\A$ on a (finite or infinite) word $w$ is a sequence $r$ of transitions that starts in the initial state and respects the transition relation; that is $r=t_0, t_1, t_2, \ldots$, such that for every $i$, we have $t_{i}=\trans{q}{w[i]:x }{q'}$ and  $t_{i+1}=\trans{q'}{w[i+1]:x' }{q''}$, where $t_{i},t_{i+1}\in\delta$. We write $|r|$ for the length of $r$ (where $|r|=\infty$ for an infinite run $r$).
	The \emph{value} of $r$ is $\A(r)=\sum_{i=0}^{|r|-1} \frac{\gamma(r(i))}{\lambda^i}$.
	The \emph{value} of $\A$ on a word $w$ is $\A(w) = \inf \{\A(r) \St r \text{ is a run of } \A \text{ on } w \}$.
	
	If for every $q \in Q$ and $\sigma \in \Sigma$, we have $|\{ q' \St (q,\sigma,q')\in\delta \}| \geq 1$, intuitively meaning that $\A$ cannot get stuck, we say that $\A$ is {\em complete}.
	It is natural to assume that discounted-sum automata are complete, and we adopt this assumption, as dead-end states, which are equivalent to states with infinite-weight transitions, break the property of the decaying importance of future events.
	An NDA is \emph{deterministic} (abbreviated DDA) 
	if its transition relation maps every state and letter to a singleton.
	Automata $\A$ and $\A'$ are \emph{equivalent}, denoted by $\A\equiv \A'$, if for every word $w$, $\A(w) = \A'(w)$.
	
	The \emph{cost} of reaching a state $q$ of an NDA $\A$ over a finite word $u$ is $\Cost(q,u) = \min \{\A(r) \St$ $r$ is a run of $\A$ on $u$ ending in $q$ $\}$, where $\min\emptyset = \infty$. 
	The \emph{gap} of a finite run $r$ (for reaching the value $0$)\footnote{In some papers, e.g., \cite{BH14}, depending on the context, the gap is defined a little differently, with respect to an optimal run of $\A$ on $u$, rather than with respect to the value $0$.} is $\Gap(r)=\lambda^{|r|}\A(r)$, 
	and the \emph{gap} of a state $q$ over a finite word $u$ is $\Gap(q,u)=\lambda^{|u|}\Cost(q,u)=\min \{\Gap(r) \St \mbox{$r$ is a run of $\A$ on $u$ ending in $q$} \}$. 
	Intuitively, the gap of a run $r$ stands for the weight that a continuation $r'$ of $r$ should save, such that the total value of $r\con r'$ will be $0$.
	
	We end the section with the claim made in the Introduction about the \LeqNEF problem.
	
	\begin{proposition}\label{cl:LeqNEF}
		The \LeqNEF problem can be solved in \PSpace.
	\end{proposition}
	\begin{proof}
		Given an NDA $\A$, one can first consider the \LNEF problem, getting in polynomial time an answer for whether there exists a word $w$, such that $\A(w)<0$. If yes, we are done.
		
		Otherwise, we know that all of the automaton finite runs have value at least $0$, and we should check whether there exists a run with value exactly $0$. 
		We may solve it by linear reduction to the `constrained generalized target discounted-sum problem' on finite words, the $CGTDS^F$ problem considered in \cite{TDS}, which has a \PSpace solution \cite[Theorem 25]{TDS}.
		
		The $CGTDS^F$ problem asks, given a finite set $S$ of letters, each having a rational weight, a regular language $L\subseteq S^*$, and a target rational value $t$, whether there exists a finite word $u\in L$, such that its discounted-sum is exactly $t$.		
		In the reduction, we set $t$ to be $0$, $S$ to be $\A$'s transitions, each weighted by its weight in $\A$, and $L$ to be the safety language, obtained by considering $\A$ as a DFA over the alphabet $S$, whose states are all accepting, restricted to nonempty words (namely, intersected with $S^+$). 
	\end{proof}
	Notice that the above technique, of finding a $0$-valued finite run, is not enough for solving the exact-value problem, since there might be many runs over a word, some of which with value $0$ and some with negative values, in which case the value of the word will not be $0$.
	
	\section{Characterizing the Decision Problems via Gap-Trees}\label{sec:Characterization}
	We characterize the exact-value and nonuniversality problems of an NDA by the gap-tree of its computations over all finite words (\cref{cl:GapTreeCharacterization}). It will directly imply that all of these problems are in RE or coRE, and will be further used in \cref{sec:Reductions} for the reduction proofs.
	
\begin{figure}[h]
		\centering
		\begin{tikzpicture}[semithick,initial text=, every initial by arrow/.style={|->},state/.style={circle, draw, thick, minimum size=0.9cm,inner sep=0,outer sep=0}]
			
			\begin{scope}[xshift=0cm,yshift=0cm]
				\node[anchor=west]  (A) at (-1.25,1.75) {\large$\A$};
				
				\node[state,initial] (q0) at (0,0) {$q_0$};
				\node[state] (q1) at (2,0) {$q_1$};
				
				\draw[->, loop above] (q0) to node[above]{a:4, b:0} (q0) ;
				\draw[->,bend left] (q0) to node[above]{a:4} (q1) ;
				\draw[->,bend left] (q1) to node[above]{b:0} (q0) ;
				\draw[->, loop above] (q1) to node[above,xshift=0.3cm]{a:-5, b:-12} (q1) ;
				
			\end{scope}
			
			\begin{scope}[xshift=10cm,yshift=0cm]
				\node[anchor=west]  (T) at (-5.5,1.75) {\large The gap-tree $T$ of $\A$};
				\node(root) at (-1.0,1.5) {$\pair{0,\infty}$};
				\node(a) [below of = root, xshift = -1.75cm, yshift = 0cm] {$\pair{10,10}$};
				\node(b) [below of = root, xshift = 1.75cm, yshift = 0cm] {$\pair{0,\infty}$};
				\node(aa) [below of = a, xshift = -0.8cm, yshift = 0cm] {$\pair{35,\frac{25}{2}}$};
				\node(ab) [below of = a, xshift = 0.8cm, yshift = 0cm] {$\pair{25,-5}$};
				\node(ba) [below of = b, xshift = -0.8cm, yshift = 0cm] {$\pair{10,10}$};
				\node(bb) [below of = b, xshift = 0.8cm, yshift = 0cm] {$\pair{0,\infty}$};
				\node(dots) [rotate=90, below of = root, xshift = -2.4cm, yshift = 1.0cm] {\large $\cdots$};
				
				\draw[-] (root) to node[above]{a} (a) ;
				\draw[-] (root) to node[above]{b} (b) ;
				\draw[-] (a) to node[left, xshift = 0.05cm, yshift = 0.05cm]{a} (aa) ;
				\draw[-] (a) to node[right, xshift = -0.05cm, yshift = 0.07cm]{b} (ab) ;
				\draw[-] (b) to node[left, xshift = 0.05cm, yshift = 0.05cm]{a} (ba) ;
				\draw[-] (b) to node[right, xshift = -0.05cm, yshift = 0.07cm]{b} (bb) ;
				
			\end{scope}
			
		\end{tikzpicture}
		
		\caption{An NDA $\A$ with discount factor $\lambda=\frac{5}{2}$ and the first levels of its gap-tree $T$. The nodes in $T$ are pairs, in which the left element corresponds to the gap of $q_0$ over the word leading from the root of $T$ to that node, and the right element corresponds to the gap of $q_1$ over this word.}
		\label{fig:GapTree}
	\end{figure}
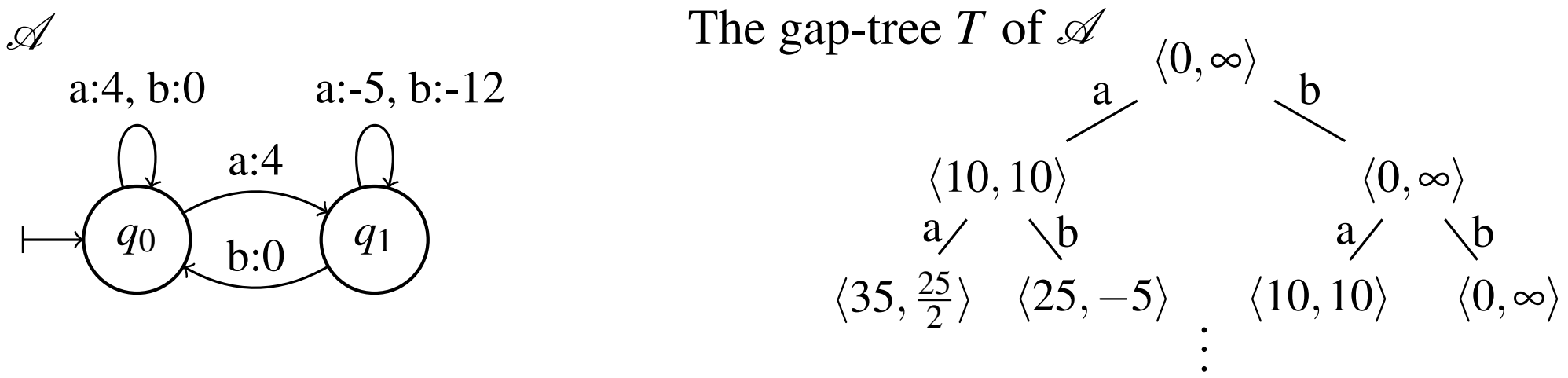

	The \emph{gap-tree} of an NDA $\A$ with $n$ states over an alphabet $\Sigma$ is the full $\Sigma^*$-tree (namely, the tree with a node for every word in $\Sigma^*$, whose root is $\emptyword$, and the children of a node $u\in\Sigma^*$ are $u\cdot \sigma$, for every $\sigma\in\Sigma$, reached from $u$ by an edge labeled $\sigma$), where the value of a node is the $n$-tuple of gaps of $\A$'s states. See \cref{fig:GapTree} for an example.
	
	Note that the gaps in the tree can be computed iteratively, based only on the gaps of the parent node and the weights of the last transitions. Indeed, recall that for a state $q$ and a finite word $u=v\cdot\sigma$, we have $\Gap(q,u)=\lambda^{|u|}\Cost(q,u)$, where $\Cost(q,u)$ is the value of the minimal-valued run $r$ of $\A$ on $u$ reaching $q$. 
	Let $q'$ be the state that $r$ reaches reading $v$, and $x$ the weight of $r$'s last transition (over $\sigma$). Then
	\begin{align*} 
		\Gap(q,u) &=\lambda^{|u|}\Cost(q,u) =  \lambda\cdot\lambda^{|u|-1}(\Cost(q',v)+\lambda^{1-|u|}x)\\
		&= \lambda (\lambda^{|u|-1}\Cost(q',v) + \lambda^{|u|-1} \lambda^{1-|u|}x) = \lambda (\Gap(q',v) + x)
	\end{align*}
	
	Observe that once a gap of a run is too big, positively or negatively, the gaps of all runs extending it will be, from that point on, positive or negative, respectively, growing toward $\pm\infty$. Formally, consider an NDA $\A$ with discount factor $\lambda$ and maximal weight $m$ in absolute value. The \emph{recovery bound} of $\A$ is $B=\frac{m\cdot\lambda}{\lambda-1}$, and a gap $g\in\Rat$ with respect to $\A$ is said to be \emph{unrecoverable} if $|g|>B$ (cf.\ gap-unrecoverability in NDA determinization~\cite{BH14}).
	A node in the gap-tree is said to be unrecoverable if the minimal gap in it is unrecoverable. A gap or a node that is not unrecoverable is called \emph{recoverable}.
	
	\begin{lemma}\label{cl:Unrecoverable}
		Consider an NDA $\A$ and a run $r$ of $\A$ whose gap $g$ is unrecoverable. Then all finite and infinite runs of $\A$ that extend $r$ have positive values if $g$ is positive and negative values if $g$ is negative. 
	\end{lemma}
	\begin{proof}
		Let $m$ be $\A$'s maximal weight in absolute value, and let $B$ be its recovery bound. Consider a run $r$ with an unrecoverable gap $g=B+\delta$ for $\delta>0$. (Wlog, we assume $g$ to be positive.) 
		Since the next gap $g_{next}$ of a run extending $r$ is at least $\lambda(g- m)$, we have:
		\begin{equation*}
			\resizebox{\textwidth}{!}{%
				$g_{next} \geq \lambda(B+\delta - m) = \lambda(\frac{m\cdot\lambda}{\lambda-1} +\delta - m)
				= \frac{\lambda}{\lambda-1} (m\cdot\lambda + \delta(\lambda-1) - m(\lambda-1)) = \frac{\lambda\cdot m}{\lambda-1} + \lambda \cdot \delta = B + \lambda \cdot \delta$
			}
		\end{equation*}
		
		By induction on $i$, the gap $g_i$ of a run $r_i$ extending $r$ by $i$ transitions is at least $B + \lambda^i  \delta$, implying that:
		$$\A(r_i) = \frac{g_i}{\lambda^{|r|+i}}
		\geq \frac{B + \lambda^i  \delta}{\lambda^{|r|+i}}
		= \frac{B}{\lambda^{|r|+i}} + \frac{\lambda^i  \delta}{\lambda^{|r|+i}}
		\geq \frac{\lambda^i  \delta}{\lambda^{|r|+i}}
		= \frac{\delta}{\lambda^{|r|}}$$
		Hence, all prefixes of length at least $|r|$ of an infinite run $r'$ extending $r$ have a value at least the constant $\frac{\delta}{\lambda^{|r|}}$, implying that the value of $r'$ is at least that positive constant.	
	\end{proof}
	
	\begin{lemma}\label{cl:GapTreeCharacterization}
		Consider an NDA $\A$, and let $T$ be its gap-tree. Then for $\A$:
		\begin{enumerate}
			\item \ExactF ~~~~~~~~~~~\, is True iff there is a non-root node in $T$ whose minimal gap is $0$.
			\item \GeqNUF  is True iff there is a non-root node in $T$ whose minimal gap is at least $0$.
			\item \GNUF is True iff there is a node in $T$ whose minimal gap is strictly positive.
			\item \ExactI ~~~~~~~~~~~~ \,is False iff there is a level of $T$, such that for every node at that level it holds that its minimal gap is unrecoverable (the gap may be positive or negative).
			\item \GeqNUI \;is False iff there is a level of $T$, such that for every node at that level it holds that its minimal gap is negative and unrecoverable.
			\item \GNUI \,is True iff there is a node in $T$ whose minimal gap is positive and unrecoverable.
		\end{enumerate}
	\end{lemma}
	\begin{proof}
		Claims 1-3 are straightforward, as for every state $q$ of $\A$ and finite word $u$, we have $\Gap(q,u)=\lambda^{|u|}\Cost(q,u)$, implying that a gap is negative or $0$ or positive if and only if the corresponding best run of $\A$ on $u$ reaching $q$ is negative or $0$ or positive, respectively. Then, since the minimal gap within a node $u$ of the gap-tree $T$ corresponds to the gap of the best run of $\A$ on $u$, the required result follows. (In Claims 1 and 2 we exclude the root of $T$, which corresponds to the empty word, since the considered words are nonempty.)
		
		For Claims 4 and 6 we use the following observation. Consider an infinite word $w$, and let $c_i$ be the minimal value of a run of $\A$ on $w[0..i{-}1]$, namely, the minimal gap in the node $w[0..i{-}1]$ of $T$ divided by $\lambda^i$. Then $|\A(w)-c_i|\leq\frac{B}{\lambda^i}$ for every $i$, and thus $\A(w)=\lim_{i\to\infty}c_i$.
		Indeed, extending a run of length $i$ to an infinite run changes its value by at most $\sum_{j\geq i}\frac{m}{\lambda^j}=\frac{B}{\lambda^i}$, where $m$ is the maximal weight in absolute value. Hence, every infinite run on $w$ has value at least $c_i-\frac{B}{\lambda^i}$, while extending a run of length $i$ with value $c_i$ to an infinite run (recall that $\A$ is complete) gives a run on $w$ with value at most $c_i+\frac{B}{\lambda^i}$.
		
		Claim 4: if there is a level in $T$ all of whose nodes are unrecoverable, then by \cref{cl:Unrecoverable} all the finite and infinite runs extending them will not be equal to $0$, implying the required result. As for the other direction, if in every level there is a recoverable node, then by \cref{cl:Unrecoverable} its parent node must also be recoverable, implying that the recoverable nodes form an infinite subtree. By K\"onig's lemma, it has an infinite path, labeled by some infinite word $w$. The minimal gaps along this path are bounded by the recovery bound of $\A$ in absolute value, namely $|c_i|\leq\frac{B}{\lambda^i}$ for every $i$, implying by the above observation that $\A(w)=0$.
		
		Claim 5: if there is a level all of whose nodes are unrecoverable with a negative gap, then by \cref{cl:Unrecoverable} all the infinite runs extending them will have negative values, implying the required result. If there is no such level, then either in every level there is a recoverable node, in which case we fall into Claim 4 proved above, or there is a level with a node whose minimal gap is positive and unrecoverable, in which case we fall into Claim 6 proved below.
		
		Claim 6: if there is a node whose minimal gap is positive and unrecoverable, then by \cref{cl:Unrecoverable} all infinite runs extending it will have positive values, implying the required result. If there is no such node, then for every infinite word $w$ and every $i$, the minimal gap in the node $w[0..i{-}1]$ is at most $B$, implying by the above observation that $\A(w)\leq 0$.
	\end{proof}
	
	\begin{theorem}\label{cl:ReCoRe}
		The \ExactF, \GeqNUF, \GNUF, and  \GNUI problems are in RE and the \ExactI and \GeqNUI problems are in coRE.
	\end{theorem}
	\begin{proof}
		It directly follows from \cref{cl:GapTreeCharacterization}, as a positive or negative witness for each of the problems can be found by unfolding the gap-tree of the NDA, until reaching a node or a level of the tree that characterizes a witness.
	\end{proof}

	\section{Reductions between the Problems}\label{sec:Reductions}
	We begin in \cref{sec:GeqToExact} with a simple construction that reduces the $\geq$-nonuniversality problem to the exact-value problem, with respect to both finite and infinite words. 
	
	Next, in \cref{sec:GOnFiniteAndInfiniteWords}, we establish interreducibility between the $>$-nonuniversality problems on finite and infinite words. We build on the gap-tree characterization of the problems (\cref{cl:GapTreeCharacterization}), and  manipulate  the automaton transition weights, such that the gap characterization of one problem reduces to the gap characterization of the other.
	
	In \cref{sec:GeqAndGOnFiniteWords}, we provide interreductions between the $\geq$- and $>$-nonuniversality problems on finite words. Unlike the reductions of  \cref{sec:GOnFiniteAndInfiniteWords}, here we cannot manipulate directly the transition weights of a given $\lambda$-NDA $\A$. We thus first construct a DFA $\D$ that recognizes the finite sequences of weights from $\A$ whose $\lambda$-discounted-sum is $0$. We then construct a $\lambda$-NDA $\H$ from the product of $\A$ and $\D$, and manipulate its transition weights in two opposite ways into $\lambda$-NDAs $\B$ and $\C$, where both $\B$ and $\C$ do not have $0$-valued runs, and such that the $>$-nonuniversality and $\geq$-nonuniversality problems of $\A$ reduce, respectively, to the $\geq$-nonuniversality problem of $\B$ and to the $>$-nonuniversality problem of $\C$.
	
	Finally, in \cref{sec:ExactToGeqOnFiniteWords}, we present the most involved reduction, from the exact-value problem to the $\geq$-nonuniversality problem on finite words. 
	While in the reductions of \cref{sec:GeqAndGOnFiniteWords}, we manipulated  $0$-valued runs, in this case we need to manipulate runs on finite words $u$, such that there is no $0$-valued run of $\A$ on $u$. That is, we cannot manipulate a run $r$ according to its own value, but need to consider all runs of $\A$ on the word $u$ on which $r$ runs. 
	
	We accomplish it via a series of five constructions.
	We start by building the DFA $\D$, as done in \cref{sec:GeqAndGOnFiniteWords}, just without the dead-end state $(\cdot)$. 
	We then take the product of $\A$ and $\D$, however this time as an NFA $\J$, which we trim, recognizing words in $\Sigma^*$ on which $\A$ has a $0$-valued run. We further determinize $\J$ into a DFA $\K$ and then construct a $\lambda$-NDA by taking the product of $\A$ and $\K$. Finally, we modify the transition weights in this $\lambda$-NDA to obtain a $\lambda$-NDA $\P$, such that there is a finite word $u$ with $\A(u)=0$ iff there is a finite word $u$ with $\P(u)\geq 0$.
	
	As all the considered problems are decidable when the discount factor $\lambda$ is an integer \cite{BH14,ComparatorAutomataInQuantitativeVerification,RBV23,AD24}, we assume in our proofs that $\lambda$ is a non-integer.

	\subsection{From $\geq$-Nonuniversality to Exact-Value}\label{sec:GeqToExact}
	
\begin{figure}[h]
		\centering
		\begin{tikzpicture}[semithick,initial text=, every initial by arrow/.style={|->},state/.style={circle, draw, thick, minimum size=0.75cm,inner sep=0,outer sep=0}]
			
			\node[anchor=west]  (AA) at (-0.2,0) {\Large$\A'$};
			
			\node[state,initial] (q) at (2,-0.75) {}; 
			\draw[->, loop right] (q) to node[above]{$\Sigma,0$} (q);
			
			\node[draw, rectangle, rounded corners=5pt, minimum width=1.4cm, minimum height=1.4cm, align=center, right=2cm of q] (box2) {\large$\A$};
			\node[left= 0.5cm of box2, inner sep=0pt]  (dot) {};
			
			\draw[|->] (dot) to (box2);
			
			\draw[rounded corners=10pt] (0.75,-1.75) rectangle (6.5,0.25);

		\end{tikzpicture}
		
		\caption{The $\geq$-nonuniversality problem of an NDA $\A$ reduces, by the simple construction above, as explained in the proof of \cref{cl:GEQNUtoEV}, to the exact-value problem of the NDA $\A'$.}
		\label{fig:AdditionalZeroLoop}
	\end{figure}
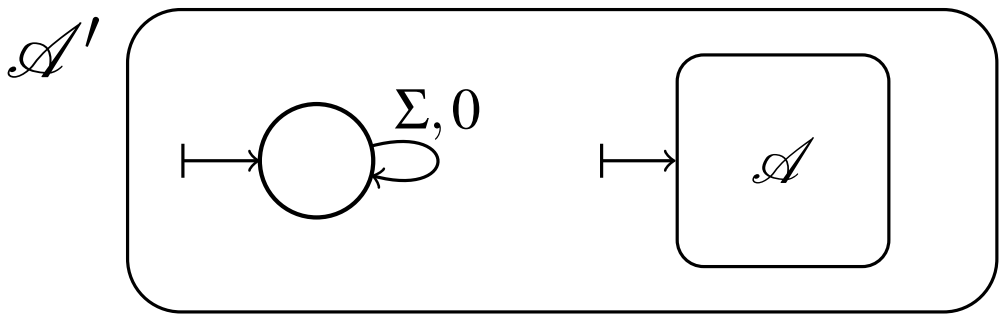

	By a simple construction (\cref{fig:AdditionalZeroLoop}), we obtain that the exact-value problem is at least as difficult as the $\geq$-nonuniversality problem, with respect to both finite and infinite words.
	\begin{theorem}\label{cl:GEQNUtoEV}
		If \ExactF (resp.\ \ExactI) is decidable then so is \GeqNUF (resp.\ \GeqNUI).
	\end{theorem}
	\begin{proof}
		Given an NDA $\A$, we construct an NDA $\A'$ similar to $\A$, except for having an additional initial state with a $0$-weighted self-loop over all alphabet letters; see \cref{fig:AdditionalZeroLoop}. (Technically, we defined in \cref{sec:Preliminaries} that an NDA has a single initial state. The NDA $\A'$ can have a single initial state, whose outgoing transitions are as of both of the considered initial states.)
		We claim that there is a word $w$ s.t.\ $\A(w)\geq 0$ iff there is a word $w$ s.t.\ $\A'(w) = 0$.
		
		\noindent$\Rightarrow$: Consider a word $w$, such that $\A(w)\geq 0$. Then all runs of $\A$ on $w$ have value at least $0$, and thus all the runs of $\A'$ in its part that is identical to $\A$ have value at least $0$. Hence, due to the additional state of $\A'$, whose self-loop run on $w$ has value $0$, the value of $\A'$ on $w$ is $0$. 
		
		\noindent$\Leftarrow$: Consider a word $w'$, s.t.\ $\A'(w')=0$. By the construction of $\A'$, it follows that all the runs of $\A'$ on $w'$ in its part that is identical to $\A$ have value at least $0$. Hence, the value of $\A$ on $w'$ is at least $0$.
	\end{proof}
	
	\subsection{Between $>$-Nonuniversality on Finite and Infinite Words}\label{sec:GOnFiniteAndInfiniteWords}
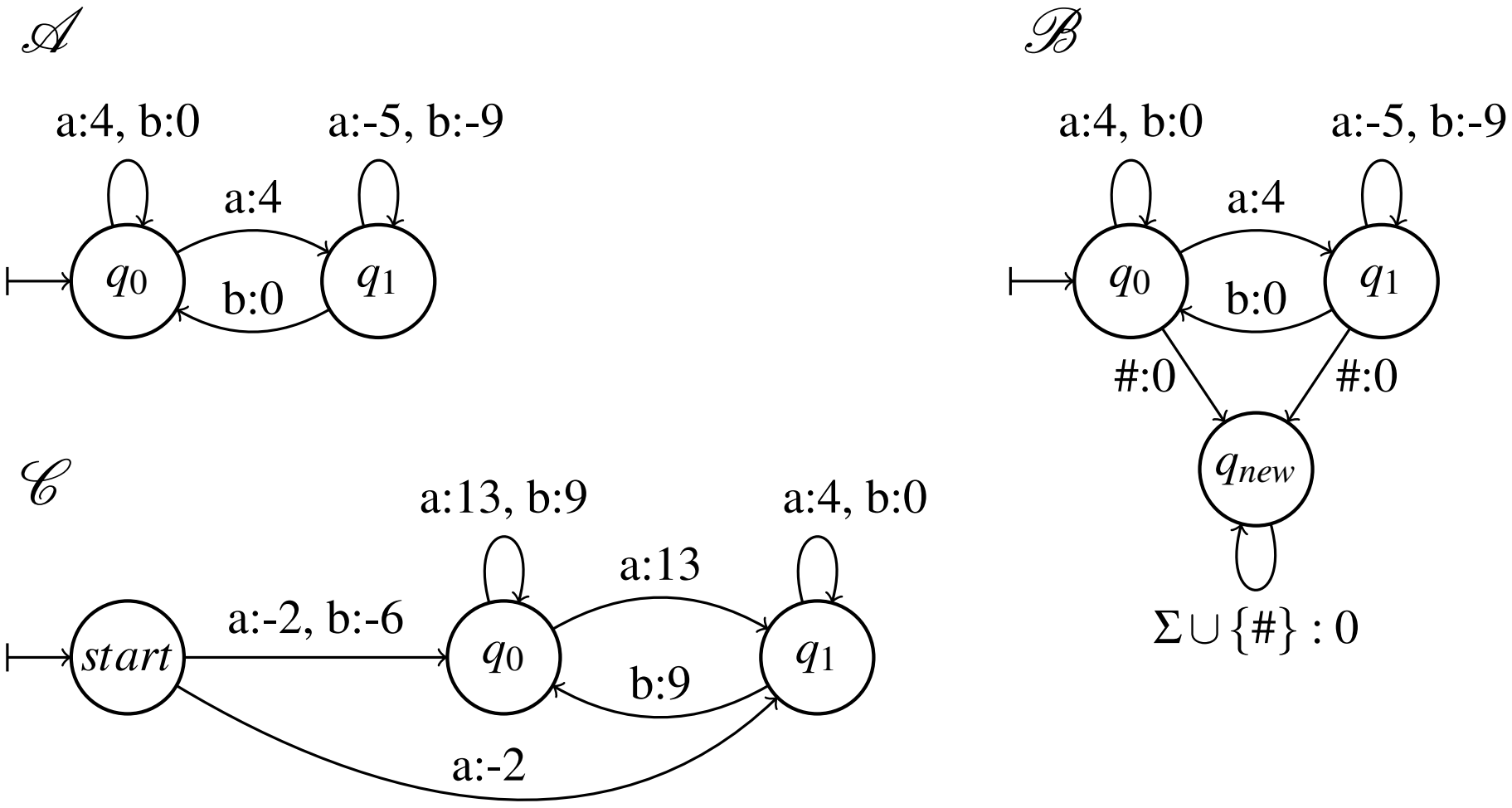
\begin{figure}[h!]
		\centering
		\begin{tikzpicture}[semithick,initial text=, every initial by arrow/.style={|->},state/.style={circle, draw, thick, minimum size=0.9cm,inner sep=0,outer sep=0}]
			\tikzset{good/.style={accepting}}
			\tikzset{tooBig/.style={fill=red!20}}
			\tikzset{odd/.style={fill=orange!20}}

			\begin{scope}[xshift=0cm,yshift=0cm]
				\node[anchor=west]  (A) at (-1.0,2.0) {\Large$\A$};
				
				\node[state,initial] (q0) at (0,0) {$q_0$};
				\node[state] (q1) at (2,0) {$q_1$};
				
				\draw[->, loop above] (q0) to node[above]{a:4, b:0} (q0) ;
				\draw[->,bend left] (q0) to node[above]{a:4} (q1) ;
				\draw[->,bend left] (q1) to node[above]{b:0} (q0) ;
				\draw[->, loop above] (q1) to node[above,xshift=0.3cm]{a:-5, b:-9} (q1) ;
			\end{scope}
			
			\begin{scope}[xshift=8cm,yshift=0cm]
				\node[anchor=west]  (A) at (-1.0,2.0) {\Large$\B$};
				
				\node[state,initial] (q0) at (0,0) {$q_0$};
				\node[state] (q1) at (2,0) {$q_1$};
				\node[state] (q2) at (1,-1.5) {$q_{new}$};
				
				\draw[->, loop above] (q0) to node[above]{a:4, b:0} (q0) ;
				\draw[->,bend left] (q0) to node[above]{a:4} (q1) ;
				\draw[->,bend left] (q1) to node[above]{b:0} (q0) ;
				\draw[->, loop above] (q1) to node[above,xshift=0.3cm]{a:-5, b:-9} (q1) ;
				\draw[->] (q0) to node[left]{\#:0} (q2) ;
				\draw[->] (q1) to node[right]{\#:0} (q2) ;
				\draw[->, loop below] (q2) to node[below]{$\Sigma\cup\{\#\}:0$} (q2) ;
			\end{scope}
			
			\begin{scope}[xshift=3cm,yshift=-3.0cm]
				\node[anchor=west]  (A) at (-4,1.4) {\Large$\C$};
				
				\node[state,initial] (qin) at (-3,0) {$\start$}; 
				\node[state] (q0) at (0,0) {$q_0$};
				\node[state] (q1) at (2.5,0) {$q_1$};
				
				\draw[->] (qin) to node[above]{a:-2, b:-6} (q0) ;
				\draw[->,bend right,in=225] (qin) to node[above]{a:-2} (q1) ;
				
				\draw[->, loop above] (q0) to node[above]{a:13, b:9} (q0) ;
				\draw[->,bend left] (q0) to node[above]{a:13} (q1) ;
				\draw[->,bend left] (q1) to node[above]{b:9} (q0) ;
				\draw[->, loop above] (q1) to node[above,xshift=0.3cm]{a:4, b:0} (q1) ;
			\end{scope}

		\end{tikzpicture}
		
		\caption{An NDA $\A$ with discount-factor $\lambda=\frac{5}{2}$; the $\lambda$-NDA $\B$ obtained from $\A$ by adding $0$-valued transitions over a fresh letter $\#$ from all states to a new state with $0$-weighted self-loop over all alphabet letters; and the $\lambda$-NDA $\C$, obtained from $\A$ by subtracting $\frac{B}{\lambda}$, where $B$ is $\A$'s recovery bound (15 in this case), from the weights of the transitions going out of a new initial state $\start$, and adding $B-\frac{B}{\lambda}$ to the weights of all other transitions. By \cref{cl:GNUFequalsGNUI}, the $>$-nonuniversality problems of $\A$ on finite and infinite words reduce,  respectively, to the $>$-nonuniversality problem of $\B$ on infinite words, and to the $>$-nonuniversality problem of $\C$ on finite words.}
		\label{fig:GNUFequalsGNUI}
		
	\end{figure}

	The reduction from the finite-word setting to the infinite-word setting is straightforward: we adapt the original $\lambda$-NDA $\A$ by adding $0$-valued transitions over a fresh letter $\#$ from all states to a new state with $0$-weighted self-loop over all alphabet letters (see the NDA $\B$ in \cref{fig:GNUFequalsGNUI}), thus ``prolonging'' the positive finite runs to infinite ones. 
	
	The reduction in the other direction is more involved. We build on the gap-tree characterization of the problems  (\cref{cl:GapTreeCharacterization}), according to which there exists an infinite word on which $\A$ has a strictly positive value iff there is a node in its gap-tree whose minimal gap is above the recovery bound $B$. Then, we show how to construct a $\lambda$-NDA $\C$ whose gap-tree is similar to that of $\A$, except that all its gaps are smaller by $B$ than those in $\A$. We achieve this by reducing $\frac{B}{\lambda}$ from the weight of the initial transitions of $\A$, and adding $B-\frac{B}{\lambda}$ to all other transition weights. (See the NDA $\C$ in \cref{fig:GNUFequalsGNUI}.) Since there exists a finite word on which $\C$ has a strictly positive value iff there is a node in its gap-tree whose minimal gap is strictly positive, we get the required reduction.
	
	\begin{theorem}\label{cl:GNUFequalsGNUI}
		\GNUF is decidable if and only if~ \GNUI is.
	\end{theorem}
	\begin{proof}\
		\noindent {I.}	
		Reducing \GNUF to \GNUI is straightforward: Given an NDA $\A$ over an alphabet $\Sigma$, we construct from it an NDA $\B$, by adding a new sink state $q_{new}$ with a $0$-weighted self-loop over all alphabet letters, and $0$-valued transitions to $q_{new}$ from all states over a fresh letter $\#$. (See an example in \cref{fig:GNUFequalsGNUI}.)
		
		Then, a positive-valued optimal run $r$ in $\A$ over a finite word $u$ implies a positive-valued optimal run $r'$ in $\B$ over the infinite word $u\#^\omega$.
		As for the other direction, consider an infinite word $w$, for which $\B(w)>0$. 
		If $w$ is in the form $u\# v$, for some finite word $u\in\Sigma^*$ and infinite word $v\in(\Sigma\cup\{\#\})^\omega$, then the value of $\B$ on $u$ and on $w$ is the same, and since $u$ does not have the letter $\#$, so is the value of $\A$ on it.
		Otherwise, namely when $w$ does not have the letter $\#$, we have that $\A(w)>0$. By the characterization of the problems provided in \cref{cl:GapTreeCharacterization}, it follows that there is a node in the gap-tree of $\A$ whose minimal gap is positive and unrecoverable, and therefore the value of $\A$ on the finite word leading to this node is strictly positive.
		
		\vspace{0.2cm}
		\noindent {II.}	
		Reducing \GNUI to \GNUF is obtained by shifting-down all gaps by the recovery bound: Given an NDA $\A$ with recovery bound $B$, we construct from it an NDA $\C$ (see an example in \cref{fig:GNUFequalsGNUI}), by 
		\begin{itemize}
			\item adding a special initial state $\start$, and copying all the transitions going out of the original initial state of $\A$ to go out also from $\start$;
			\item subtracting $\frac{B}{\lambda}$ from the weights of the transitions going out of $\start$; and 
			\item adding $B-\frac{B}{\lambda}$ to the weights of all other transitions.
		\end{itemize}
		
		Observe that $\A$ and $\C$ have the same finite and infinite runs (except for the initial state in $\C$ being $\start$), and while their values and gaps are different, since the weight changes across the board, the value of a run $r$ on a word $w$ is smaller than or equal to or bigger than the value of a run $r'$ on the same word $w$ in $\A$ iff it is the case in $\C$. (Indeed, runs on the same word have the same length, and the values of finite runs of the same length are shifted by the same amount.) Note also that $\C$ preserves the values of infinite runs, as the discounted sum of the weight changes along an infinite run is $-\frac{B}{\lambda}+\frac{B-\frac{B}{\lambda}}{\lambda-1}=0$.
		
		We claim that for every finite run $r$ with gap $g$ in $\A$, we have that its gap in $\C$ is $g-B$.
		Indeed,  we prove it by induction on the length of $r$. The base case is immediate by the construction of $\C$, as the gap in $\A$ of a run with a single transition with weight $x$ is $\lambda x$, and in $\C$ it is  $\lambda (x-\frac{B}{\lambda})=\lambda x-B$.
		For the induction step, recall that if the gap of a run $r$ is $g$ then the gap of a run $r'$ that extends $r$ with a single transition of weight $x$ is $g'=\lambda (g + x)$. Thus, by the induction assumption, the gap of $r$ in $\C$ is $g-B$, and by the construction of $\C$, the gap of $r'$ in $\C$ is $\lambda (g-B+ x+B-\frac{B}{\lambda})=\lambda (g+ x-\frac{B}{\lambda})=\lambda (g+ x) - B = g'-B$.
		
		Thus, $\A$ and $\C$ have the same gap-trees, just that all gaps in $\C$'s tree are smaller by $B$ than the gaps in $\A$'s tree.
		Now, by the characterization provided in \cref{cl:GapTreeCharacterization}, if \GNUF is True for $\C$ then there is a node in its gap-tree whose minimal gap is positive, implying that it is above the recovery bound $B$ in $\A$'s gap-tree, implying that \GNUI is True for $\A$. 
		Analogously, if \GNUF is False for $\C$ then all nodes in its gap-tree have minimal gap at most $0$, implying that all nodes in $\A$'s gap-tree have minimal gap at most $B$, implying that \GNUI is False for $\A$.
	\end{proof}
	
	\subsection{Between $\geq$-Nonuniversality and $>$-Nonuniversality on Finite Words}\label{sec:GeqAndGOnFiniteWords}
\begin{figure}[ht]
		\resizebox{\textwidth}{!}{
			\begin{tikzpicture}[semithick,initial text=, every initial by arrow/.style={|->},state/.style={circle, draw, thick, minimum size=0.9cm,inner sep=0,outer sep=0}]
				\tikzset{good/.style={}}
				\tikzset{tooBig/.style={fill=red!20}}
				\tikzset{den/.style={fill=orange!20}}
				
				\node[anchor=west,align=left]  (A) at (-1.0,4.5) {{\large Gap exploration}\\
					The gaps relevant to finite\\ 
					$W$-weighted sequences whose\\
					$\lambda$-discounted-sum is $0$.\\
					$\lambda=\frac{5}{2}; ~~W=\{-8, -6, -5, 0, 4\}$};
				
				\node[anchor=west]  (ATooBig) at (7,-2.0) {{\color{red} Red gaps}: Too big/small from here on};
				\node[anchor=west]  (AOdd) at (7,-2.5) {{\color{orange} Orange gaps}: $2^{i>0}$ denominator onwards};
				
				\node[state,initial, good] (Eps) at (0,0) {$0$}; 
				\foreach \n/\x/\y/\l/\f in {
					a/2/2/{10}/good,
					c/2/0.66/{\frac{-25}{2}}/den,
					d/2/-0.66/{-15}/tooBig,
					e/2/-2/{-20}/tooBig,		
					aa/4/2/{35}/tooBig,
					ab/4/0.66/{25}/tooBig,
					ac/4/-0.66/{\frac{25}{2}}/den,
					ae/4/-2/{5}/good,
					aea/6/0.66/{\frac{45}{2}}/den,
					aed/6/-0.66/{\frac{-5}{2}}/den,
					aee/6/-2/{\frac{-15}{2}}/den}
				{
					\node[state,\f] (\n) at (\x,\y) {$\l$}; 
				}
				
				++
				
				\foreach \from/\to/\lab in 
				{
					Eps/a/4, 
					Eps/c/-5,
					Eps/d/-6,
					Eps/e/-8,
					a/aa/4, 
					a/ab/0,
					a/ac/~-5,
					a/ae/~-8,
					ae/aea/4, 
					ae/aed/-6,
					ae/aee/-8
				}
				{
					\draw[->] (\from) to node[above]{\lab} (\to) ;
				}
				
				\draw[->, loop above] (Eps) to node[above]{0} (Eps);
				\draw[->, loop above] (a) to node[left,yshift=-0.1cm,xshift=-0.1cm]{-6} (a);
				\draw[->,bend left=70] (ae) to node[right,xshift=1.4cm]{-5} (Eps) ;
				\draw[->] (ae) to node[right]{0} (ac);
				
				\begin{scope}[xshift=8cm,yshift=2.5cm]
					
					\node[anchor=west,align=left]  (D) at (-0.75,2.5) {\Large$\D$\\
						The resulting DFA over $W$ recognizing\\
						the $0$-valued finite sequences.};
					
					\node[state, initial left,accepting] (q0) at (0,0) {$0$};
					\node[state] (q10) at (2,0) {$10$};
					\node[state] (q5) at (4,0) {$5$};
					\node[state] (qd) at (2,-2.5) {$\cdot$};
					
					\draw[->] (q0) to node[above]{4} (q10) ;
					\draw[->] (q10) to node[above]{-8} (q5) ;
					\draw[->,bend right=60] (q5) to node[right,xshift=0.5cm,yshift=0.1cm]{-5} (q0) ;
					\draw[->, loop above] (q0) to node[above]{0} (q0);
					\draw[->, loop above] (q10) to node[left,yshift=-0.1cm,xshift=-0.1cm]{-6} (q10);
					\draw[->, loop right] (qd) to node[above]{$W$} (qd);
					\draw[->] (q0) to node[left]{$W\setminus\!\{\text{0,4}\}$} (qd) ;
					\draw[->] (q10) to node[right,xshift=-0.0cm,yshift=0.6cm]{-5,0,4} (qd) ;
					\draw[->] (q5) to node[right]{$W\setminus\!\{\text{-5}\}$} (qd) ;
					
				\end{scope}
			\end{tikzpicture}
		}
		\caption{An example for the construction of the DFA $\D$ along the proof of \cref{cl:DFAfor0Sequences}.
			The $(\cdot)$ state is a dead-end state, added if we need the automaton to be complete (as in the proof of \cref{cl:GEfEqualsGf}), and omitted otherwise (as in the proof of \cref{cl:ExactToGeq}.)
		}
		\label{fig:ZeroSequencesDFA}
		
	\end{figure}
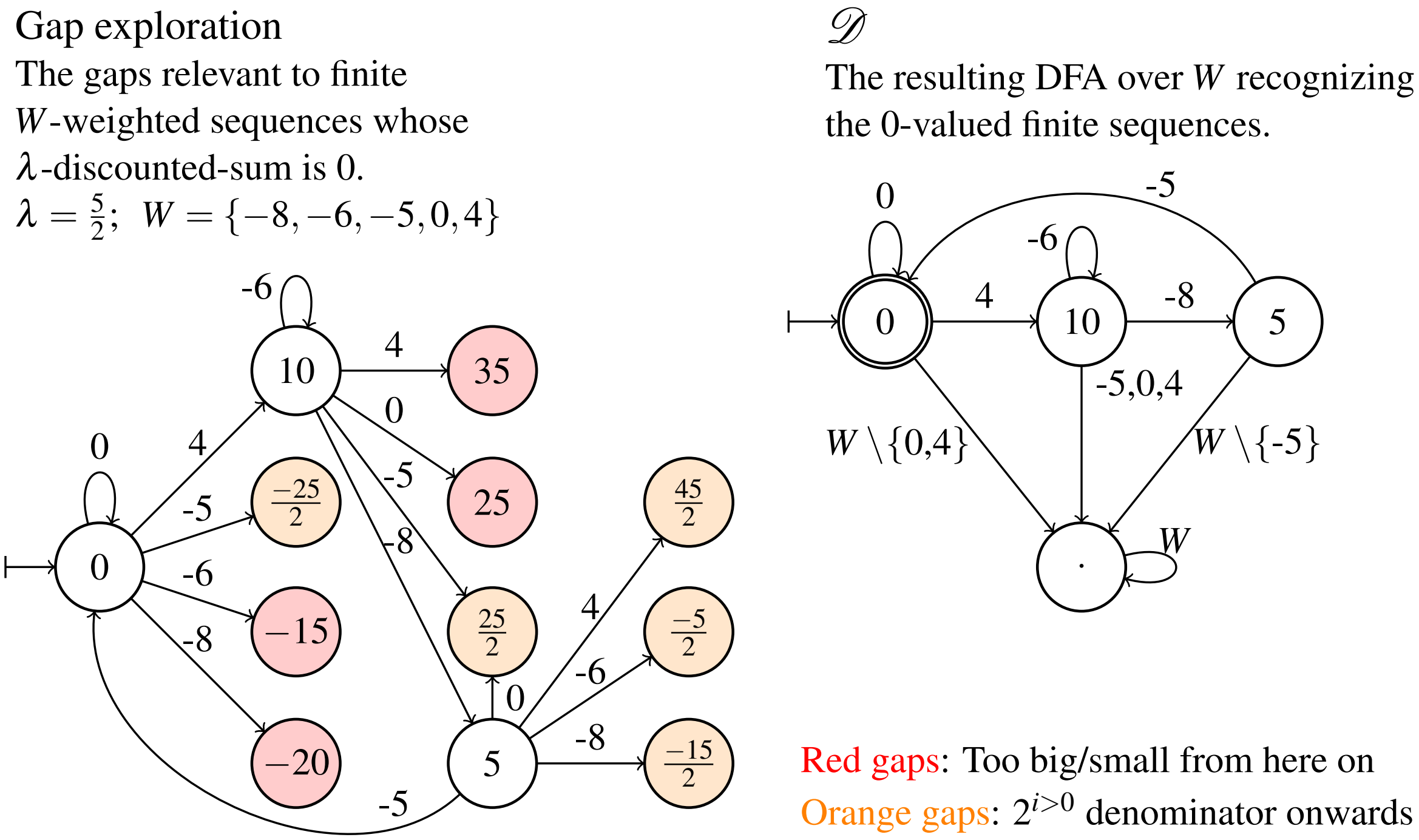

	A first key observation for the considered reductions is that, given a rational discount factor $\lambda>1$ and a finite set $W$ of rational weights, it is decidable in \PSpace whether there exists a non-empty finite sequence of weights from $W$ such that its $\lambda$-discounted sum is $0$ \cite[Theorem 25]{TDS}.
	Following the arguments in \cite{TDS}, given a $\lambda$-NDA $\A$, we construct a DFA $\D$ whose alphabet is the set of weights of $\A$, such that $\D$ accepts a finite sequence of weights if and only if its $\lambda$-discounted-sum is $0$ (see \cref{cl:DFAfor0Sequences} below and an example in \cref{fig:ZeroSequencesDFA}).
	
	The states of $\D$ correspond to the relevant gaps along a finite sequence of weights in $W$ whose $\lambda$-discounted-sum is $0$. 
	The idea behind the existence of $\D$ is that after a bounded number of steps along a sequence, the gap must either return to a previously visited gap, be too big or too small for allowing for a $0$-valued sequence, or have a denominator with too high a power of some prime factor of the denominator of $\lambda$, a property that persists in all additional steps, not allowing for a $0$-valued sequence. 
	$\D$'s only accepting state is its initial state (whose gap is $0$), states from which the initial state is not reachable are removed, and if we need $\D$ to be complete, as in the proof of \cref{cl:GEfEqualsGf}, we add to it a ``dead-end'' state ($\cdot$) to which all dead-end transitions go.
	
	The \emph{gap} of a finite sequence $\rho=x_0x_1\cdots x_{n-1}$ of weights is $\lambda^n\sum_{i=0}^{n-1}\frac{x_i}{\lambda^i}$, namely, $\lambda^n$ times its $\lambda$-discounted-sum. Note that the gap of a run equals the gap of its sequence of weights.
	
	\begin{lemma}\label{cl:DFAfor0Sequences}
		Given a discount factor $\lambda\in\Rat\cap(1,\infty)$ and a finite set $W\subseteq\Rat$ of weights, we can build 
		a DFA $\D$ recognizing the finite sequences in $W^*$ whose $\lambda$-discounted-sum is $0$. Moreover, every state $d$ of $\D$ is associated with a gap $g_d$, such that every sequence leading $\D$ from its initial state to $d$ has gap $g_d$, and every non-initial state $d$ satisfies $|g_d|<B$, where $B=\frac{m\cdot\lambda}{\lambda-1}$ for $m$ the maximal weight of $W$ in absolute value.
	\end{lemma}
	
	\begin{proof}
		Consider a discount factor $\lambda=\frac{a}{b}$ in reduced form, and a finite set $W=\{w_1,\ldots,w_k\}$ of rational weights, for which $m\in\Rat$ is the maximal weight in absolute value, and $c\in\Nat\setminus\{0\}$ is the minimal common denominator (so $w_i\in\frac{1}{c}\Int$ for every $i$). Let $B=\frac{m\cdot\lambda}{\lambda-1}$.
		
		We build the DFA $\D$ by starting to explore the, possibly infinite, tree $T$ of gaps of $W$-weighted sequences, as detailed below, while turning it into a DFA, as detailed next. See an example in \cref{fig:ZeroSequencesDFA}.
		
		\ProofPart{The tree $T$}	
		The root of $T$ has gap $0$, and every node $x$ of $T$ with gap $g$ has the children nodes $x_1,\ldots,x_k$ with gaps $g_i=\lambda (g + w_i)$, for $i\in[1..k]$. Note that the gap of a node is the gap of the sequence of weights leading to it from the root.
		
		Observe that a node at level $i$ of $T$ has a gap that can be represented in the form $\frac{v}{b^{i}\cdot c}$ (not necessarily in reduced form), for some $v\in\Int$.
		Indeed, this holds for the root, with $v=0$, and if it holds for a node with gap $g=\frac{v}{b^{i}\cdot c}$, then its child with the weight $w=\frac{z}{c}$, for some $z\in\Int$, has the gap $\frac{a}{b}\left(\frac{v}{b^{i}\cdot c}+\frac{z}{c}\right)=\frac{a(v+b^i\cdot z)}{b^{i+1}\cdot c}$.
		
		\ProofPart{The DFA $\D$}	
		While generating $T$, we remove a node $x$ (and thus do not explore its continuation) if its gap $g$ falls into at least one of the following cases:
		\begin{enumerate}
			\item $g$ is the same as the gap of an already generated node $x'$. In this case, the parent of $x$ has a transition to $x'$ instead of to $x$.
			\item $g$ is unrecoverable, namely $|g|>B$.
			\item The denominator of $g$'s reduced form does not divide $c$.
		\end{enumerate}
		
		We make the resulting graph a DFA $\D$ by setting the root node to be the initial and only accepting state, and trimming it, namely, removing all states from which the initial state is not reachable (together with their incident transitions). We associate with every state $d$ of $\D$ the gap $g_d$ of the node it stands for.
		When we need $\D$ to be complete, as in the proof of \cref{cl:GEfEqualsGf}, we add to it a ``dead-end'' state ($\cdot$) to which all dead-end transitions go, and when we do not need it, as in the proof of \cref{cl:ExactToGeq}, it is omitted.
		
		Notice that $\D$ is finite, since the gaps of its states are pairwise distinct (by Item 1), have an absolute value at most $B$ (by Item 2), and have a denominator dividing $c$ (by Item 3), and there are finitely many such rational numbers.
		
		\ProofPart{Correctness}	
		We show below that each of the changes above to $T$ does not influence the sequences of $W$-weights whose $\lambda$-discounted-sum is $0$, namely, whose gap is $0$:
		\begin{enumerate}
			\item Since two nodes with the same gap have the same subtree, a transition to $x'$ instead of to $x$ makes no change in the generated gap sequences.
			
			\item The absolute value of any gap continuing $g$ will be bigger than the absolute value of $g$ (see the proof of \cref{cl:Unrecoverable}), so no continuation of it can lead to the gap $0$.
			
			\item Consider a node with a gap $g$ whose reduced denominator, denoted by $\mathrm{den}(g)$, does not divide $c$. Then there is a prime $\pi$ such that $\nu_\pi(\mathrm{den}(g))>\nu_\pi(c)$, where $\nu_\pi(n)$ is the exponent of $\pi$ in the prime factorization of $n$. Since $g$ can be represented in the form $\frac{v}{b^{i}\cdot c}$, it must be that $\pi$ divides $b$, and thus does not divide $a$. Also, $\nu_\pi(g)=-\nu_\pi(\mathrm{den}(g))<-\nu_\pi(c)$.
			
			We claim that every child of that node has a gap $g'$ for which $\nu_\pi(g')<-\nu_\pi(c)$ as well, from which it follows that no continuation of that node can lead to the gap $0$ (as $\nu_\pi(0)=\infty$).
			Indeed, $g'=\lambda(g+w)$ for some weight $w\in W$. Since $\nu_\pi(w)\geq-\nu_\pi(c)>\nu_\pi(g)$, we have that $\nu_\pi(g+w)=\nu_\pi(g)$. Thus, $\nu_\pi(g')=\nu_\pi(a)-\nu_\pi(b)+\nu_\pi(g)=\nu_\pi(g)-\nu_\pi(b)<\nu_\pi(g)<-\nu_\pi(c)$.
			
			\item Removing states from which the initial state is not reachable does not change the accepted sequences, as the initial state is the only accepting one.
		\end{enumerate}
		
		\ProofPart{The gaps of the states}
		By the construction, the initial state has gap $0$, and a transition over a weight $w$ from a state with gap $g$ leads to a state with gap $\lambda(g+w)$. Hence, every sequence leading $\D$ from its initial state to a state $d$ has gap $g_d$. 
		
		As for the last property, consider a non-initial state $d$ of $\D$, and assume, towards a contradiction, that $|g_d|\geq B$. By Item 2, $|g_d|=B$, and $B>0$ (if $B=0$ then all weights are $0$, so all gaps are $0$, and $\D$ has a single state). Assume that $g_d=B$ (the case of $-B$ is symmetric). Then the gap of every child of $d$ is at least $\lambda(B-m)=B$, and by induction, the gap of every state reachable from $d$ is at least $B>0$. Hence, the initial state, whose gap is $0$, is not reachable from $d$, contradicting that $\D$ is trimmed.
	\end{proof}

	Given an NDA $\A$, let $\D$ be the corresponding DFA as per \cref{cl:DFAfor0Sequences}. 
	\cref{cl:GEfEqualsGf} below shows that the \GeqNUF and \GNUF problems are interreducible, by manipulating the product $\H$ of $\A$ and $\D$. 
	Notice that $\H$ augments the states of $\A$ with the gaps that might occur along finite runs of $\A$ whose $\lambda$-discounted-sum is $0$. 
	
	Observe that our usage of $\H$ does not aim at deciding whether there exists a \emph{word} $w$, such that $\A(w)=0$, since there might be several runs of $\A$ on $w$, some of which with value $0$ and some with value below $0$, in which case $\A(w)$ will be negative.
	We use it in a somewhat opposite way, for getting NDAs $\B$ and $\C$ very similar to $\A$, but in which there cannot be a finite run with value $0$.
	
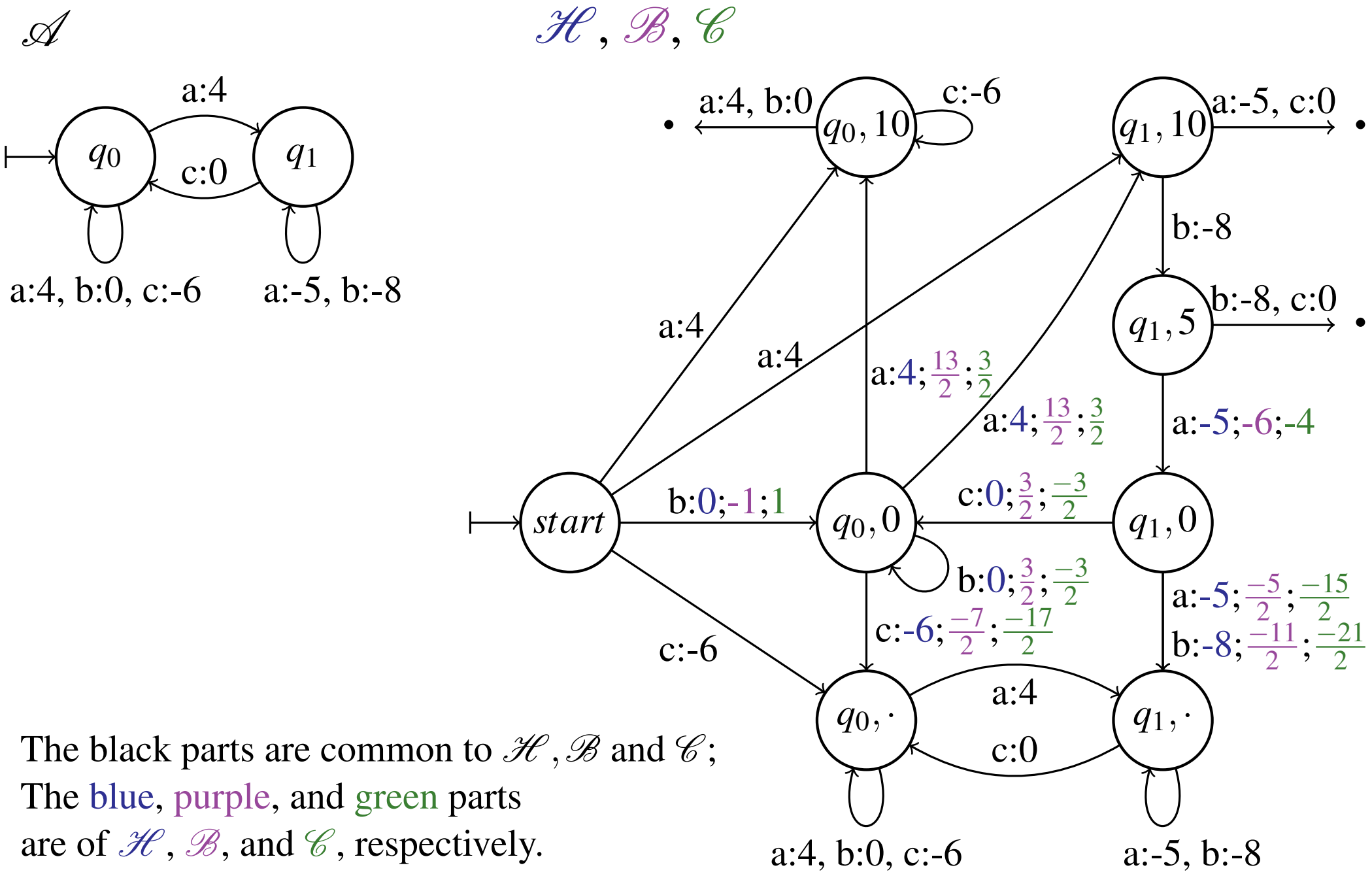
\begin{figure}[h]    
		\centering	
		\begin{tikzpicture}[semithick,initial text=, every initial by arrow/.style={|->},state/.style={circle, draw, thick, minimum size=1cm,inner sep=0,outer sep=0}]
			\tikzset{good/.style={accepting}}
			\tikzset{tooBig/.style={fill=red!20}}
			\tikzset{odd/.style={fill=orange!20}}

			\begin{scope}[xshift=0cm,yshift=2cm]
				\node[anchor=west]  (A) at (-1.0,1.3) {\Large$\A$};
				
				\node[state,initial] (q0) at (0,0) {$q_0$};
				\node[state] (q1) at (2,0) {$q_1$};
				
				\draw[->, loop below] (q0) to node[below]{a:4, b:0, c:-6} (q0) ;
				\draw[->,bend left] (q0) to node[above]{a:4} (q1) ;
				\draw[->,bend left] (q1) to node[above]{c:0} (q0) ;
				\draw[->, loop below] (q1) to node[below,xshift=0.3cm]{a:-5, b:-8} (q1) ;
			\end{scope}
			
			\begin{scope}[xshift=-1.0cm,yshift=-4.5cm]
				
				\node[anchor=west,align=left]  (Explanation) at (0,0cm) 
				{The black parts are common to $\H, \B$ and $\C$;\\
					The {\color{Blue} blue}, {\color{Purple} purple}, and {\color{OliveGreen} green} parts\\
					are of {\color{Blue} $\H$}, {\color{Purple} $\B$}, and {\color{OliveGreen} $\C$}, respectively.};
			\end{scope}
			
			\begin{scope}[xshift=4.7cm,yshift=-1.7cm]
				
				\node[anchor=west,align=left]  (H) at (-0.5,5cm) {\Large {\color{Blue} $\H$}, {\color{Purple} $\B$}, {\color{OliveGreen} $\C$}};
				
				\node[state,initial] (qin) at (0,0) {$\start$}; 
				\foreach \n/\x/\y\l in {
					q010/3/4/{q_0,10},
					q00/3/0/{q_0,0},
					q0d/3/-2/{q_0,\cdot},
					q110/6/4/{q_1,10},
					q15/6/2/{q_1,5},
					q10/6/0/{q_1,0},
					q1d/6/-2/{q_1,\cdot}}
				{
					\node[state] (\n) at (\x,\y) {$\l$}; 
				}
				
				\node (d1) at (1,4cm) {\Huge $\cdot$};
				\node (d2) at (8,4cm) {\Huge $\cdot$};
				\node (d3) at (8,2cm) {\Huge $\cdot$};
				
				\foreach \from/\to/\lab/\loc/\xs/\ys in 
				{
					qin/q010/a:4/left/0/0,
					qin/q110/a:4/left/-0.5/-0.3,
					qin/q00/b:{\color{Blue} 0};{\color{Purple} -1};{\color{OliveGreen} 1}/above/0.1/-0.1,
					qin/q0d/c:-6/below/-0.3/0,
					q00/q010/a:{\color{Blue} 4};{\color{Purple} $\frac{13}{2}$};{\color{OliveGreen} $\frac{3}{2}$}/right/-0.1/-0.5,
					q00/q0d/c:{\color{Blue} -6};{\color{Purple} $\frac{-7}{2}$};{\color{OliveGreen} $\frac{-17}{2}$}/right/-0.05/-0.1,
					q110/q15/b:-8/right/-0.05/0,
					q15/q10/a:{\color{Blue} -5};{\color{Purple} -6};{\color{OliveGreen} -4}/right/-0.05/0,
					q10/q1d/a:{\color{Blue} -5};{\color{Purple} $\frac{-5}{2}$};{\color{OliveGreen} $\frac{-15}{2}$}/right/-0.05/0.25,
					q10/q1d/b:{\color{Blue} -8};{\color{Purple} $\frac{-11}{2}$};{\color{OliveGreen} $\frac{-21}{2}$}/right/-0.05/-0.25,
					q10/q00/c:{\color{Blue} 0};{\color{Purple} $\frac{3}{2}$};{\color{OliveGreen} $\frac{-3}{2}$}/above/0.1/-0.1,
					q010/d1/{a:4, b:0}/above/0/-0.05,
					q110/d2/{a:-5, c:0}/above/0/-0.05,
					q15/d3/{b:-8, c:0}/above/0/-0.05%
				}
				{
					\draw[->] (\from) to node[\loc,xshift=\xs cm,yshift=\ys cm]{\lab} (\to) ;
				}
				
				\draw[->, loop below,out=345, in=300, looseness=5] (q00) to node[right,xshift=-0.0cm,yshift=-0.0cm]{b:{\color{Blue} 0};{\color{Purple} $\frac{3}{2}$};{\color{OliveGreen} $\frac{-3}{2}$}} (q00) ;
				
				\draw[->,bend right=10] (q00) to node[right,xshift=-0.7cm,yshift=-0.8cm]{a:{\color{Blue} 4};{\color{Purple} $\frac{13}{2}$};{\color{OliveGreen} $\frac{3}{2}$}} (q110) ;
				
				\draw[->, loop right] (q010) to node[above,yshift=0.1cm]{c:-6} (q010) ;
				\draw[->, loop below] (q0d) to node[below]{a:4, b:0, c:-6} (q0d) ;
				\draw[->,bend left] (q0d) to node[below]{a:4} (q1d) ;
				\draw[->,bend left] (q1d) to node[above]{c:0} (q0d) ;
				\draw[->, loop below] (q1d) to node[below,xshift=0.3cm]{a:-5, b:-8} (q1d) ;

			\end{scope}

		\end{tikzpicture}
		
		\caption{An NDA $\A$ with discount-factor $\lambda=\frac{5}{2}$ and set of weights $W=\{-8,-6,-5,0,4\}$, the $\lambda$-NDA $\H$ obtained by the product of $\A$ and the DFA $\D$ of \cref{fig:ZeroSequencesDFA}, as per \cref{cl:DFAfor0Sequences}, and the adaptation of $\H$ to $\lambda$-NDAs $\B$ and $\C$ ``bypassing'' the $0$-valued finite runs, as per \cref{cl:GEfEqualsGf}. The edges to the dots ({\Large $\cdot$}) continue to the state $(q_0,\cdot)$ or to the state $(q_1,\cdot)$; we trim them for the drawing clarity. By \cref{cl:GEfEqualsGf}, the $>$-nonuniversality and $\geq$-nonuniversality problems of $\A$ reduce, respectively, to the $\geq$-nonuniversality problem of $\B$ and to the $>$-nonuniversality problem of $\C$.}
		\label{fig:ZeroRunsNDA}
		
	\end{figure}

	We obtain $\B$ and $\C$ from $\H$, by ``bypassing'' states with gap $0$, in two opposite ways (see an example in \cref{fig:ZeroRunsNDA}). In $\B$, we reduce by $1$ the weights of all transitions that enter a state $q$ of $\H$ with gap $0$, and compensate on it by increasing by $\lambda$ the weights of all transitions going out of $q$; in $\C$, we increase by $1$ the weights of the incoming transitions and reduce by $\lambda$ the weights of the outgoing transitions.
	
	Observe that both $\B$ and $\C$ do not have the value $0$ on any word. 
	In $\C$, the value of a word $w$ increases, compared to its value in $\A$, if and only if $\A(w)= 0$, while $\C(w)=\A(w)$ if $\A(w)<0$ or $\A(w)>0$. 
	In $\B$, the value of a word $w$ decreases if $\A(w)= 0$ and might decrease if $\A(w)< 0$, while $\B(w)=\A(w)$ if $\A(w)>0$. 
	As a result, the $>$-nonuniversality and $\geq$-nonuniversality problems of $\A$ reduce, respectively, to the $\geq$-nonuniversality problem of $\B$ and to the $>$-nonuniversality problem of $\C$.

	\begin{theorem}\label{cl:GEfEqualsGf}
		\GeqNUF is decidable if and only if~ \GNUF is.
	\end{theorem}
	\begin{proof}
		Consider an NDA $\A$ over an alphabet $\Sigma$ with states $Q$ and discount factor $\lambda$, and let $W$ be the set of its transition weights. We construct a DFA $\D$, as per \cref{cl:DFAfor0Sequences}, recognizing the finite sequences in $W^*$ whose $\lambda$-discounted-sum is $0$. Let $D$ denote $\D$'s states, and $\iota_\D$ its initial, and only accepting, state.
		
		We then construct a $\lambda$-NDA $\H$ over $\Sigma$ by taking the product of $\A$ and $\D$, having the states $Q\times D$, and transitions $\trans{\pair{q,d}}{\sigma:x}{\pair{q',d'}}$, such that there are transitions $\trans{q}{\sigma:x}{q'}$ in $\A$ and $\trans{d}{x}{d'}$ in $\D$. Notice that $\H$ augments the states of $\A$ with the gaps relevant to finite runs leading to gap (and value) $0$, or if there is no such gap, with the `dead-end' state ($\cdot$) of $\D$. We further slightly change $\H$, such that its initial state is not returned to, by having a special initial state $\start$, and copying all the transitions going out of the original initial state to go out also from $\start$.
		
		Now, we construct from $\H$ two $\lambda$-NDAs, $\B$ and $\C$, both ``bypassing'' the $0$-gaps of $\H$, where $\B$ does it with temporarily-lower-weight transitions and $\C$ with temporarily-higher-weight transitions (see \cref{fig:ZeroRunsNDA}).
		Formally, $\B$ and $\C$ have the same states and transitions as $\H$, while having the following weight changes to transitions going into and out of states $\pair{q,\iota_\D}$ of $\H$ (namely, states of $\H$ having a $0$-gap):
		\begin{itemize}
			\item For every transition $\trans{\pair{q',d\neq\iota_\D}}{\sigma:x}{\pair{q,\iota_\D}}$ and $\trans{\start}{\sigma:x}{\pair{q,\iota_\D}}$, we change in $\B$ the weight from $x$ to $x-1$ and in $\C$ to $x+1$.
			\item For every transition $\trans{\pair{q,\iota_\D}}{\sigma:x}{\pair{q',d\neq\iota_\D}}$, we change in $\B$ the weight from $x$ to $x+\lambda$ and in $\C$ to $x-\lambda$.
			\item For every transition $\trans{\pair{q,\iota_\D}}{\sigma:0}{\pair{q',\iota_\D}}$ (notice that the weight of a transition that keeps the gap $0$ must be $0$), we change in $\B$ the weight from $0$ to $+\lambda-1$ and in $\C$ to $-\lambda+1$.
		\end{itemize}
		
		We claim that for every word $w$, we have:
		\begin{enumerate}
			\item If $\A(w)>0$ then $\A(w)=\B(w)=\C(w)$. 
			\item If $\A(w)=0$ then $\B(w)<0$ and $\C(w)>0$.
			\item If $\A(w)<0$ then $\B(w)\leq \A(w)$ and $\C(w)= \A(w)$.
		\end{enumerate}
		
		Before proving these three claims, notice that they imply the required results: 
		Checking whether there exists a word $w$ such that $\B(w)\geq 0$ provides the answer to whether there exists a word $w$, such that $\A(w)>0$; and 
		checking whether there exists a word $w$ such that $\C(w)> 0$ provides the answer to whether there exists a word $w$, such that $\A(w)\geq 0$.
		
		For the correctness of Claims 1--3, observe that $\H$, $\B$, and $\C$ have the same runs, while:
		\begin{itemize}
			\item Every finite run that does not end in a state $\pair{q,\iota_\D}$ has the same value in $\H$, $\B$ and $\C$. Indeed, if the run does not go through a $\pair{q,\iota_\D}$ state then it has the same sequence of weights in $\H$, $\B$, and $\C$. If it does go through a $\pair{q,\iota_\D}$ state then the  $-1$ weight decrease in $\B$'s transition entering $\pair{q,\iota_\D}$ is  compensated by the addition of $+\lambda$ in the outgoing transition, and analogously, in the other direction, in $\C$. As for transitions between two states having the $0$-gap (or a self-loop over such a state), the gap $-\lambda$ that is created in $\B$ when entering a $0$-gap state (as $\lambda(0-1)=-\lambda$) is preserved by the $+\lambda-1$ weight of the self-transition, since the $+\lambda$ part compensates on the previous $-\lambda$ gap, and the $-1$ part creates a new $-\lambda$ gap, and analogously for the preservation of a $+\lambda$ gap in $\C$.
			\item  Every finite run that ends in a state $\pair{q,\iota_\D}$ has the value $0$ in $\H$ (since the gap is $0$), a negative value in $\B$ (since the last weight along the run is smaller in $\B$ than in $\H$), and a positive value in $\C$ (since the last weight along the run is bigger in $\C$ than in $\H$).
		\end{itemize} 
		
		Now, proving the claims:
		\begin{enumerate}
			\item If $\A(w)>0$ then all runs of $\H$ on $w$ end in a positive-gap state, thus by the two observations above they have the same values in $\H$, $\B$ and $\C$, so $\A(w)=\B(w)=\C(w)$. 
			\item If $\A(w)=0$ then some runs of $\H$ on $w$ end in $0$-gap-states and possibly some in positive-gap state. Thus, by the two observations above, some runs of $\B$ on $w$ have negative values, implying that $\B(w)<0$, while all runs of $\C$ on $w$ have positive values, implying that $\C(w)>0$.
			\item If $\A(w)<0$ then some runs of $\H$ on $w$ end in negative-gap-states, possibly some in $0$-gap-states and possibly some in positive-gap states. As both $\B$ and $\C$ do not change the values of runs ending in negative-gap-states and positive-gap-states, while $\B$ decreases the values of runs ending in $0$-gap-states and $\C$ increases them, the value of $\C$ on $w$ will be the same as $\A(w)$, while the value of $\B$ on $w$ might be smaller than $\A(w)$ (if the decreased run turned to be a minimal one) or equal to $\A(w)$ (otherwise).
		\end{enumerate}
	\end{proof}	
	
	\subsection{From Exact-Value to $\geq$-Nonuniversality on Finite Words}\label{sec:ExactToGeqOnFiniteWords}
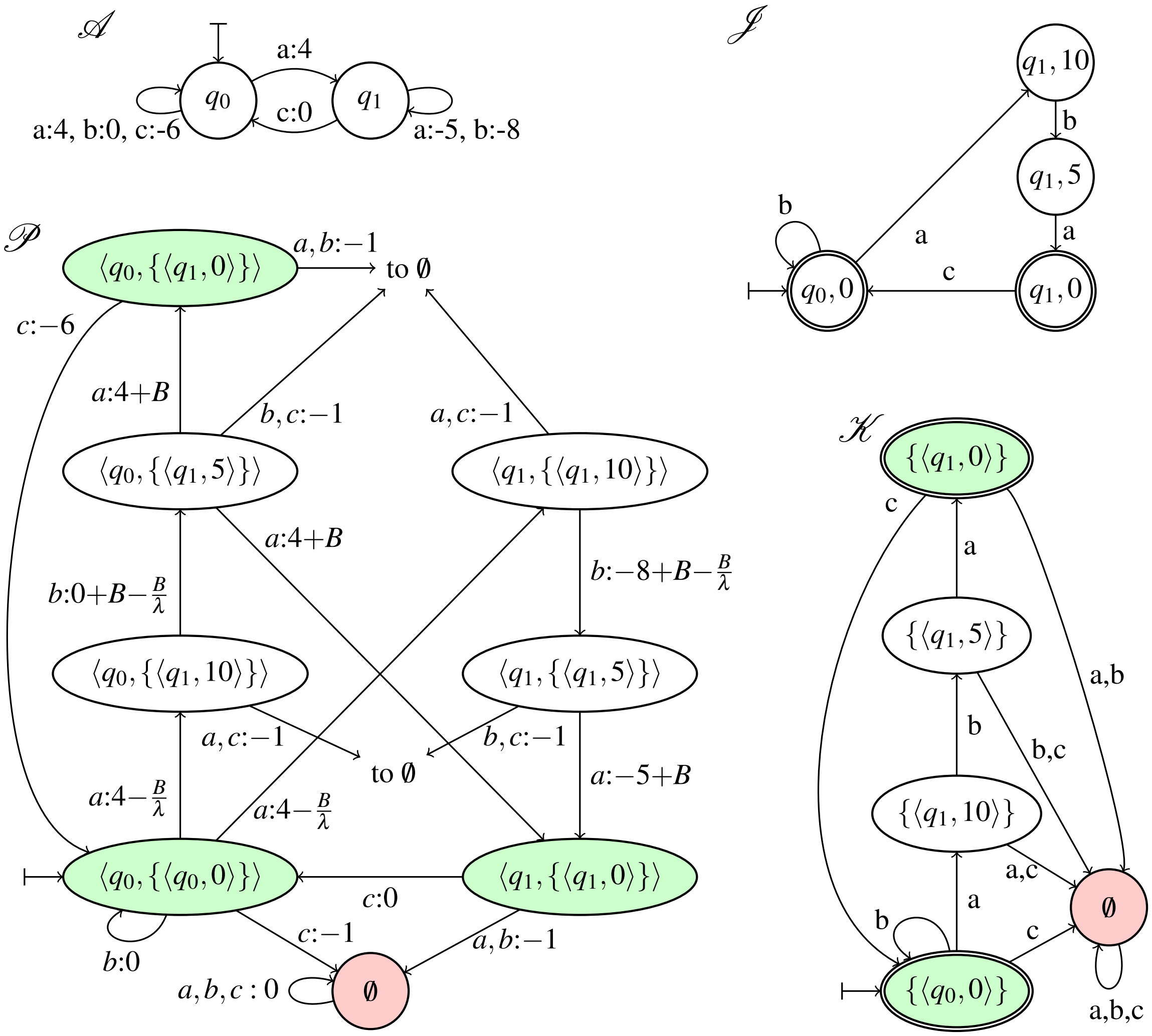
\begin{figure}[h!]
		\resizebox{\textwidth}{!}{
			\begin{tikzpicture}[semithick,initial text=, every initial by arrow/.style={|->},state/.style={circle, draw, thick, minimum size=1cm,inner sep=0,outer sep=0}]
				\tikzset{LeadTo0/.style={}}
				\tikzset{Has0/.style={fill=green!20}}
				\tikzset{ES/.style={fill=red!20}}

				\begin{scope}[xshift=0cm,yshift=1.7cm]
					\node[anchor=west]  (A) at (-2.0,1.0) {\Large$\A$};
					
					\node[state,initial above] (q0) at (0,0) {$q_0$};
					\node[state] (q1) at (2,0) {$q_1$};
					
					\draw[->, loop left] (q0) to node[below,xshift=-0.4cm,yshift=-0.1cm]{a:4, b:0, c:-6} (q0) ;
					\draw[->,bend left] (q0) to node[above]{a:4} (q1) ;
					\draw[->,bend left] (q1) to node[above]{c:0} (q0) ;
					\draw[->, loop right] (q1) to node[below,xshift=0.2cm,yshift=-0.1cm]{a:-5, b:-8} (q1) ;
				\end{scope}
				
				\begin{scope}[xshift=5.0cm,yshift=-0.8cm]
					
					\node[anchor=west,align=left]  (J) at (1.5,3.5cm) {\Large $\J$};
					
					\node[state,initial,accepting] (q00) at (3,0) {$q_0,0$}; 
					\node[state,accepting] (q10) at (6,0) {$q_1,0$}; 		
					\foreach \n/\x/\y/\l in {
						q110/6/3/{q_1,10},
						q15/6/1.5/{q_1,5}
					}
					{
						\node[state] (\n) at (\x,\y) {$\l$}; 
					}
					
					\foreach \from/\to/\lab/\loc/\xs/\ys in 
					{
						q110/q15/b/right/-0.05/0,
						q15/q10/a/right/-0.05/0,
						q10/q00/c/above/0.1/-0.0
					}
					{
						\draw[->] (\from) to node[\loc,xshift=\xs cm,yshift=\ys cm]{\lab} (\to) ;
					}
					
					\draw[->, loop above,out=100, in=145, looseness=5] (q00) to node[above,xshift=-0.0cm,yshift=-0.0cm]{b} (q00) ;	
					\draw[->] (q00) to node[right,xshift=-0.5cm,yshift=-0.8cm]{a} (q110) ;
				\end{scope}
				
				\begin{scope}[xshift=6.7cm,yshift=-10.0cm,state/.style={ellipse, draw, thick, minimum size=1cm,inner sep=0pt,outer sep=0pt}]
					
					\node[anchor=west,align=left]  (K) at (1.3,7.4cm) {\Large $\K$};
					
					\node[state,initial,accepting,Has0] (q00) at (3,0) {$\{\pair{q_0,0}\}$}; 
					\node[state,accepting,Has0] (q10) at (3,7) {$\{{\pair{q_1,0}}\}$}; 		
					
					\foreach \n/\x/\y/\l/\f  in {
						q110/3/2.33/{\{{\pair{q_1,10}}\}}/LeadTo0,
						q15/3/4.67/{\{{\pair{q_1,5}}\}}/LeadTo0,
						es/5/1.1/{\emptyset}/ES}
					{
						\node[state,\f] (\n) at (\x,\y) {$\l$}; 
					}

					\foreach \from/\to/\lab/\loc/\xs/\ys in 
					{
						q00/q110/a/right/-0.0/-0.0,
						q110/q15/b/right/-0.0/-0.0,
						q15/q10/a/right/-0.05/0,
						q00/es/c/left/0.1/0.15,
						q15/es/{b,c}/above/0.2/-0.0,
						q110/es/{a,c}/left/+0.1/-0.1
					}
					{
						\draw[->] (\from) to node[\loc,xshift=\xs cm,yshift=\ys cm]{\lab} (\to) ;
					}
					
					\draw[->, loop above,out=100, in=145, looseness=4] (q00) to node[left,xshift=-0.1cm,yshift=-0.0cm]{b} (q00) ;	
					\draw[->, bend right=40,in=245,looseness=0.85] (q10) to node[right,xshift=0.7cm,yshift=3.15cm]{c} (q00) ;	
					\draw[->, bend left=40,looseness=0.2] (q10) to node[right,xshift=0.0cm,yshift=0.0cm]{a,b} (es) ;	
					\draw[->, loop below] (es) to node[below,xshift=0.1cm,yshift=0.0cm]{a,b,c} (es) ;	
					
				\end{scope}
				
				\begin{scope}[xshift=-3.5cm,yshift=-8.5cm,state/.style={ellipse, draw, thick, minimum size=1cm,inner sep=0pt,outer sep=0pt}]
					
					\node[anchor=west,align=left]  (P) at (0.5,8.4cm) {\Large $\P$};
					
					\node[state,initial,Has0] (0q00) at (3,0) {$\pair{q_0,\{\pair{q_0,0}\}}$}; 
					
					\foreach \n/\x/\y/\l/\f  in {
						0q10/3/8/{\pair{q_0,\{{\pair{q_1,0}}\}}}/Has0,
						0q15/3/5.33/{\pair{q_0,\{{\pair{q_1,5}}\}}}/LeadTo0,
						0q110/3/2.67/{\pair{q_0,\{{\pair{q_1,10}}\}}}/LeadTo0,
						es/5.5/-1.5/{\emptyset}/ES,
						1q10/8.25/0/{\pair{q_1,\{{\pair{q_1,0}}\}}}/Has0,
						1q15/8.25/2.67/{\pair{q_1,\{{\pair{q_1,5}}\}}}/LeadTo0,
						1q110/8.25/5.33/{\pair{q_1,\{{\pair{q_1,10}}\}}}/LeadTo0}
					{
						\node[state,\f] (\n) at (\x,\y) {$\l$}; 
					}
					
					\node (d1) [right of = 0q10, xshift = 2.0cm,inner sep=2pt,outer sep=2pt] {to $\emptyset$}; 
					\node (d3) [right of = 0q110, xshift = 1.8cm,yshift=-1.3cm,inner sep=2pt,outer sep=2pt] {to $\emptyset$}; 
					
					\foreach \from/\to/\lab/\loc/\xs/\ys in 
					{
						0q00/0q110/{a{:}4{-}\frac{B}{\lambda}}/left/-0.0/-0.3,
						0q00/1q110/{a{:}4{-}\frac{B}{\lambda}}/right/-1.8/-1.8,
						0q00/es/c{:}{-}1/right/0.0/0.1,
						0q110/0q15/{b{:}0{+}B{-}\frac{B}{\lambda}}/left/+0.0/-0.3,
						0q110/d3/{a,c{:}{-}1}/above/-0.8/-0.4,
						0q15/0q10/{a{:}4{+}B}/left/0.0/-0.3,
						0q15/1q10/{a{:}4{+}B}/above/-1.0/+1.5,
						0q15/d1/{b,c{:}{-}1}/right/-0.7/-0.7,
						0q10/d1/{a,b{:}{-}1}/above/-0.0/-0.0,
						1q110/1q15/{b{:}{-}8{+}B{-}\frac{B}{\lambda}}/right/-0.0/-0.0,
						1q110/d1/{a,c{:}{-}1}/left/+0.5/-0.7,
						1q15/1q10/{a{:}{-}5{+}B}/right/-0.0/-0.0,
						1q15/d3/{b,c{:}{-}1}/right/-0.0/-0.1,
						1q10/0q00/{c{:}0}/below/0.0/-0.0,
						1q10/es/{a,b{:}{-}1}/right/0.0/-0.0				
					}
					{
						\draw[->] (\from) to node[\loc,xshift=\xs cm,yshift=\ys cm]{$\lab$} (\to) ;
					}
					
					\draw[->, loop above,out=250, in=210, looseness=3] (0q00) to node[below,xshift=0.0cm,yshift=-0.0cm]{$b{:}0$} (0q00) ;	
					\draw[->, bend right=10,in=255,out=300,looseness=0.65] (0q10) to node[left,xshift=1.0cm,yshift=3.4cm]{$c{:}{-}6$} (0q00) ;	
					\draw[->, loop left] (es) to node[left,xshift=0.0cm,yshift=0.0cm]{$a,b,c:0$} (es) ;	
					
				\end{scope}
				
			\end{tikzpicture}
		}	
		\caption{Automata constructions along the proof of \cref{cl:ExactToGeq}. Given a $\frac{5}{2}$-NDA $\A$ over an alphabet $\Sigma$ with set of weights $W$ and recovery bound $B$ ($13\frac{1}{3}$ in this case),
			we construct a DFA $\D$ as in \cref{fig:ZeroSequencesDFA} (without the dead-end state $(\cdot)$),  
			and take its product with $\A$, trimmed, to obtain the NFA $\J$, recognizing words in $\Sigma^*$ on which $\A$ has a $0$-valued run. (The product has an additional state $\pair{q_0,10}$, having only a self-loop over $c$ and thus no path to an accepting state, which is removed by the trimming.)
			We determinize it to the DFA $\K$, and obtain the $\lambda$-NDA $\P$ by certain modifications of the product of $\A$ and $\K$. 
			The green states in $\K$ and $\P$ are of type \HasZero, the uncolored ones of type \CanLeadToZero and the red states of type \CannotLeadToZero.
			By \cref{cl:ExactToGeq}, there is a finite word $u$ such that $\A(u)=0$ iff there is a finite word $u$ such that $\P(u)\geq 0$.}
		\label{fig:ExactToGeq}
	\end{figure}

	Given the exact-value problem with respect to an NDA $\A$, we aim at changing $\A$ to an NDA $\P$, such that there is a finite word $u$ with $\A(u)=0$ iff there is a finite word $u$ with $\P(u)\geq 0$. 
	Hence, in the modification of $\A$ to $\P$, we need to change the value of $\P$ to be negative on every finite word $u$ for which $\A(u)>0$. 
	However, we do not know how to recognize such words; we only know to recognize, by \cref{cl:DFAfor0Sequences}, \emph{weight sequences} whose value is $0$. 
	Nevertheless, it turns out to suffice for making the modification, as briefly explained below, formally proved in \cref{cl:ExactToGeq}, and exemplified in \cref{fig:ExactToGeq}.
	
	We first build an NFA $\J$ that recognizes words on which $\A$ has a $0$-valued \emph{run}, by taking the product of $\A$ and the DFA $\D$ of \cref{cl:DFAfor0Sequences}, and trimming it, namely, removing states that are not reachable from the initial state or from which no accepting state is reachable. (Notice that $\A$ may have the value $0$ or negative values on such words.)
	We then determinize $\J$ into a DFA $\K$, and construct a $\lambda$-NDA by the product of $\A$ and $\K$. Observe that this product NDA augments every state $q$ of $\A$ with information on whether words leading to $q$ have $0$-valued runs in $\A$ (we mark them by type \HasZero), can be extended to words having $0$-valued runs (marked by \CanLeadToZero), or cannot be continued to such words (marked by \CannotLeadToZero).
	
	We then modify this product $\lambda$-NDA into a $\lambda$-NDA $\P$, by making changes to the transition weights, depending on the type of states they go into and out of. The modifications do not change the gaps of \HasZero states, while decreasing by the recovery bound $B$ of $\A$ the gaps of \CanLeadToZero states, analogously to the way it is done in the reductions of \cref{sec:GOnFiniteAndInfiniteWords}.
	As for states of type \CannotLeadToZero, we replace them all with a sink state $(\emptyset)$ with a $0$-weighted self loop, to which all transitions have weight $(-1)$.
	
	Intuitively, $\P$ fits the bill due to the following: If for a finite word $u$, we have $\A(u)>0$, it may either be that $u$ can be continued to a word with a $0$-valued run or not. 
	In the former case, there is some run $r$ of $\A$ on $u$ whose gap is recoverable, reaching in $\P$ a state of type \CanLeadToZero, in which the gap is reduced by $B$, making it negative, and witnessing that $\P(u)<0$.
	In the latter case, let $p$ be the maximal prefix of $u$ that can be continued to a word with a $0$-valued run. Then there is a run $r$ of $\A$ on $u$, such that on its $|p|$ step, it has a recoverable value, while reaching in $\P$ a state of type \HasZero or \CanLeadToZero. Hence, its gap in $\P$ is either $0$ or negative, and on the next step it goes via a $(-1)$-weighted transition to the sink state, hence having a negative value, which will forever remain so due to the $0$-weighted self loop of the sink state.
	
	\begin{theorem}\label{cl:ExactToGeq}
		If \GeqNUF is decidable then so is \ExactF.
	\end{theorem}
	\begin{proof}
		Consider an NDA $\A$ over an alphabet $\Sigma$ with discount factor $\lambda$, states $Q$, initial state $\iota_\A$, and recovery bound $B$, and let $W$ be the set of its transition weights. 
		
		We will construct a $\lambda$-NDA $\P$ over $\Sigma$, such that there is a finite word on which $\A$ has value $0$ iff there is a finite word on which $\P$ has value at least $0$.	
		For building $\P$, we first construct a DFA $\D$, an NFA $\J$, and a DFA $\K$, as described below and demonstrated in \cref{fig:ZeroSequencesDFA,fig:ExactToGeq}.
		
		\SmallSpace
		\ProofPart{The DFA $\D$}	
		We construct a DFA $\D$, as per \cref{cl:DFAfor0Sequences}, recognizing the finite sequences in $W^*$ whose $\lambda$-discounted-sum is $0$. Let $D$ denote $\D$'s states and $\iota_\D$ its initial, and only accepting, state. (See an example in \cref{fig:ZeroSequencesDFA}, without the dead-end state $(\cdot)$.)
		If $\D$ only accepts the empty word, we do not need to continue the construction and reduction, as there is no finite word on which $\A$ has value $0$.
		
		\SmallSpace
		\ProofPart{The NFA $\J$}	
		We then construct an NFA $\J=\tuple{\Sigma,J,\iota_J,\Delta_J,F_J}$ by taking the product of $\A$ and $\D$ and trimming it. The product has the states $Q\times D$, initial state $\pair{\iota_\A,\iota_\D}$, transitions $\{ \trans{\pair{q,d}}{\sigma}{\pair{q',d'}} \St$ there are transitions $\trans{q}{\sigma:x}{q'}$ in $\A$ and $\trans{d}{x}{d'}$ in $\D\}$, and final states $Q\times\{\iota_\D\}$. The NFA $\J$ is obtained from it by keeping only the states that are reachable from the initial state and from which a final state is reachable (together with the transitions among them). Thus, $J\subseteq Q\times D$ is its set of states, $\iota_J=\pair{\iota_\A,\iota_\D}$, $\Delta_J$ its transitions, and $F_J=J\cap (Q\times\{\iota_\D\})$. 
		Notice that $\J$ recognizes the words in $\Sigma^*$, for which there exist runs of $\A$ with value $0$. (The value of $\A$ on these words need not be $0$, as it may have other runs on them with smaller values.)
		
		\SmallSpace
		\ProofPart{The DFA $\K$}	
		Next, we construct from $\J$ an equivalent DFA $\K$ with states $K$ and initial state $\iota_K$ along the subset construction. 
		Observe that every state of $\K$ is a set of pairs $\pair{q,d}$, where $q$ is a state of $\A$ and $d$ is a state of $\D$. For a word $u\in\Sigma^*$, we denote by $\K(u)$ the state of $\K$ reached after reading $u$.
		We divide the states of $\K$ into three disjoint types, where a state $k$ is of type
		\begin{itemize}
			\item \HasZero if it is accepting;
			\item \CanLeadToZero if it is not accepting and not the empty-set state;
			\item \CannotLeadToZero if it is the empty-set state.
		\end{itemize}
		Since $\J$ is trimmed, we have that for every word $u\in\Sigma^*$, the state $\K(u)$ is of type 
		\begin{itemize}
			\item \HasZero iff there exists a $0$-valued run of $\A$ on $u$;
			\item \CanLeadToZero iff there is no $0$-valued run of $\A$ on $u$, while there exists a word $v\in\Sigma^+$, such that there is a $0$-valued run of $\A$ on $u\cdot v$;
			\item \CannotLeadToZero iff there is no word $v\in\Sigma^*$, such that there is a $0$-valued run of $\A$ on $u\cdot v$.
		\end{itemize}	
		Indeed, a run of the product of $\A$ and $\D$ on $u$ ending in a state $\pair{q,d}$ is a run of $\A$ on $u$ ending in $q$, whose sequence of weights leads $\D$ to $d$. Hence, $\J$ accepts $u$ iff $\A$ has a $0$-valued run on $u$. Moreover, $\J$ has a run on $u$ iff there is a word $v\in\Sigma^*$ such that $\J$ accepts $u\cdot v$: in one direction, every state of $\J$ can reach a final state, and in the other, all the states along an accepting run of the product are reachable and can reach a final state, and thus belong to $\J$. The three cases follow.
		
		We will also use the following property. For every $u\in\Sigma^*$ and every pair $\pair{q,d}\in\K(u)$, there is a run $r$ of $\A$ on $u$ ending in $q$ whose sequence of weights leads $\D$ to $d$, and thus, by \cref{cl:DFAfor0Sequences}, the gap of $r$ is $g_d$. In particular, if $\K(u)$ is of type \CanLeadToZero, then $d\neq\iota_\D$ for every pair in it, and therefore, by \cref{cl:DFAfor0Sequences}, the gap of $r$ satisfies $|g_d|<B$.
		
		\SmallSpace
		\ProofPart{The NDA $\P$}	
		Finally, we construct a $\lambda$-NDA $\P$ over $\Sigma$ by taking the product of $\A$ and $\K$, and making some changes in it. In the product of $\A$ and $\K$, we have the states $Q\times K$, initial state $\pair{\iota_\A,\iota_K}$,  and transitions $\trans{\pair{q,k}}{\sigma:x}{\pair{q',k'}}$, such that there are transitions $\trans{q}{\sigma:x}{q'}$ in $\A$ and $\trans{k}{\sigma}{k'}$ in $\K$.
		We consider the type of a state (\HasZero, \CanLeadToZero, \CannotLeadToZero) according to the type of its $K$'s component.
		
		We then modify the transitions, such that the gaps of some states will change, depending on their types. For states of type $\HasZero$ the gaps will not change, for states of type $\CanLeadToZero$, their gaps will be $B$ below their original gaps, and states of type $\CannotLeadToZero$ will be unified into a sink state, denoted by $\NegSink$, into which the transitions will have weight $(-1)$, and which has a $0$-weighted self-loop over every letter.
		Formally, for every transition $\trans{\pair{q,k}}{\sigma:x}{\pair{q',k'}}$:
		\begin{itemize}
			\item If $k\in \HasZero$ and $k'\in \CanLeadToZero$, we change the weight from $x$ to $x-\frac{B}{\lambda}$.
			\item If $k,k'\in \CanLeadToZero$, we change the weight from $x$ to $x+B-\frac{B}{\lambda}$.
			\item If $k\in \CanLeadToZero$ and $k'\in \HasZero$, we change the weight from $x$ to $x+B$.
			\item If $k'\in \CannotLeadToZero$, we replace that transition with the transition $\trans{\pair{q,k}}{\sigma:-1}{\NegSink}$.
		\end{itemize}
		\ProofPart{Correctness}	
		Observe first that since the $\K$ component of $\P$ is deterministic, the runs of $\P$ on any word $u$ are, state-wise, the same as $\A$'s runs, when projecting the states of $\P$ to their $\A$ component.
		By arguments analogous to those given in the proof of \cref{cl:GNUFequalsGNUI}, the gaps along runs of $\P$ are the same as their counterparts in $\A$, when reaching a state of type \HasZero, and are smaller by $B$ when reaching a state of type \CanLeadToZero.
		
		We claim that there is a finite word on which $\A$ has value $0$ iff there is a finite word on which $\P$ has value at least $0$.
		Indeed:
		
		\noindent$\Rightarrow$:
		Consider a word $u\in\Sigma^*$, such that $\A(u)=0$.
		Let $r$ be a run of $\A$ on $u$ with value $0$, and let $\rho\in W^*$ be the sequence of weights resulting from $r$.
		By the construction of $\D$, we have that it accepts $\rho$.
		Since $\J$ is the trimmed product of $\A$ and $\D$, and $\K$ is equivalent to $\J$, we get that $\K$ accepts $u$.
		
		Hence, all runs of $\P$ on $u$ end in states of type \HasZero, and by the arguments above, have the same values as in $\A$. Thus, $\P(u)=0$, and in particular $\P(u)\geq 0$. 
		
		\noindent$\Leftarrow$:
		Consider a word $u\in\Sigma^*$, such that $\A(u)\neq 0$.
		We split the arguments into disjoint cases, depending on the type of the state $\K(u)$:
		\begin{itemize}
			\item \HasZero: Since there is a run of $\A$ on $u$ with value $0$, but $\A(u)\neq 0$, it follows that $\A(u)< 0$. By the arguments above, the runs of $\P$ and of $\A$ on $u$ have the same values, thus $\P(u)< 0$.
			\item \CanLeadToZero: Let $\pair{q,d}$ be a pair in $\K(u)$, and let $r$ be a run of $\A$ on $u$ ending in $q$ whose sequence of weights leads $\D$ to $d$, as in the property above. Then the gap of $r$ is $g_d$, satisfying $|g_d|<B$, and by the arguments above, the gap (and value) of the corresponding run of $\P$ on $u$ is $g_d-B$, which is negative (regardless of whether the value of $r$ is positive or negative). Hence, $\P(u)< 0$.
			\item \CannotLeadToZero: 
			Let $p$ be the longest prefix of $u$ for which $\K(p)$ is not the empty-set state, namely, that has a $0$-valued run in $\A$ or can be continued to a word on which $\A$ has a $0$-valued run. Notice that since the empty word falls into this definition, there exists such a prefix $p$, and since $u$ does not have this property, $p$ is a proper prefix of $u$. 
			Let $r$ be a $0$-valued run of $\A$ on $p$ if $\K(p)$ is of type \HasZero, and a run as in the property above, having gap $g$ with $|g|<B$, if $\K(p)$ is of type \CanLeadToZero. Then the corresponding run $\hat{r}$ of $\P$ ends in a state of type \HasZero and has a $0$ gap in the former case, and ends in a state of type \CanLeadToZero and has a negative gap in the latter case. Hence, its continuation on the suffix of $u$ from $p$ onwards starts with the $(-1)$-transition to the sink state $\NegSink$, and continues there with the $0$-weighted self loop. Hence, the resulting run of $\P$ on $u$ has a negative value, implying that $\P(u)<0$.
		\end{itemize}
		
	\end{proof}
	
	\section{Conclusions}
	In quantitative verification, the two most central measures are limit-average (mean payoff) and discounted-sum, used for system properties \cite{DiscountingInSystems,Cha07,DiscountedDeterministicMarkov}, automata valuation schemes \cite{CDH10,BH12,BH14,ComparatorAutomataInQuantitativeVerification}, game conditions \cite{ZP96,Andersson06,DDGRT10}, and temporal specifications \cite{AFHMS05,THHY12,ABK14,BCHK14}.
	
	For limit-average automata on infinite words, the strict nonuniversality problem is undecidable \cite{DDGRT10}, whereas the decidability of the non-strict variant remains open. For discounted-sum automata, decidability is open for both the nonuniversality and exact-value problems, under strict as well as non-strict comparison, on both finite and infinite words.
	
	Our reductions may help clarify the source of difficulty underlying these decision problems, and possibly contribute to resolving the four mutually interreducible cases: exact-value, $\geq$-nonuniversality, and $>$-nonuniversality on finite words, together with $>$-nonuniversality on infinite words. These problems appear to differ in nature from the exact-value and $\geq$-nonuniversality problems on infinite words, to which the target discounted-sum problem reduces.
	
	\bibliographystyle{eptcs}
	\bibliography{bib}
	
\end{document}